\documentclass[11pt,letterpaper]{article}
\usepackage[T1]{fontenc}
\usepackage[margin=1.08in,top=1in,bottom=1.02in,footskip=30pt]{geometry}
\usepackage{amsmath,amsthm,mathtools}
\usepackage{newtxtext,newtxmath}
\usepackage{microtype,booktabs}
\usepackage{tikz}
\usepackage[font=small,labelfont=bf]{caption}
\usepackage{xurl}
\definecolor{ink}{HTML}{155289}
\usepackage[pagebackref=true,colorlinks=true,linkcolor=ink,citecolor=ink,urlcolor=ink,
  pdftitle={Faster 2-Approximate All-Pairs Shortest Paths in Undirected Graphs with Polynomially Bounded Nonnegative Integer Weights},
  pdfauthor={Zhendong Zhou},pdfsubject={Graph algorithms and rectangular matrix multiplication}]{hyperref}
\usepackage[capitalize,noabbrev,nameinlink]{cleveref}
\NewDocumentCommand{\papercite}{o m m}{%
  \hyperlink{cite.#2}{#3}~%
  \IfNoValueTF{#1}{\cite{#2}}{\cite[\hyperlink{cite.#2}{#1}]{#2}}}
\renewcommand*{\backrefalt}[4]{%
  \ifcase#1\relax
  \or {\footnotesize Cited on p.~#2.}%
  \else {\footnotesize Cited on pp.~#2.}%
  \fi}
\newtheorem{theorem}{Theorem}
\newtheorem{lemma}[theorem]{Lemma}
\newtheorem{corollary}[theorem]{Corollary}
\newtheorem{observation}[theorem]{Observation}
\crefname{observation}{Observation}{Observations}
\Crefname{observation}{Observation}{Observations}
\newcommand{\Ot}{\widetilde O}
\newcommand{\T}{\mathsf T}
\newcommand{\DK}{D_K}
\newcommand{\Done}{D_{\le 1}}
\newcommand{\Dloc}{D_{\mathrm{loc}}}
\newcommand{\Dvia}{\widehat D^{S}}
\newcommand{\Dapprox}{\widetilde D_S}
\newcommand{\Tin}{T_{\mathrm{in}}}
\newcommand{\Tout}{T_{\mathrm{out}}}
\newcommand{\Pin}{\widehat D_{\mathrm{in}}}
\newcommand{\Pout}{\widehat D_{\mathrm{out}}}
\newcommand{\Pdir}{P_{\mathrm{dir}}}
\newcommand{\Dblock}{\widehat D_{\mathrm{block}}}
\newcommand{\Dleft}{\widehat D_{\mathrm{L}}}
\newcommand{\Dright}{\widehat D_{\mathrm{R}}}
\newcommand{\crossop}{\operatorname{Ext}}
\newcommand{\joinop}{\operatorname{Via}}
\newcommand{\ordp}{\mathcal W_{\preceq}}

\newcommand{\doititle}[2]{\href{https://doi.org/#1}{#2}}
\newcommand{\arxtitle}[2]{\href{https://arxiv.org/pdf/#1}{#2}}
\newcommand{\doi}[1]{\href{https://doi.org/#1}{\mbox{\nolinkurl{doi:#1}}}}
\newcommand{\SD}{\ensuremath{\tfrac{5}{2}-\tfrac{1}{2\sqrt{2}}}}
\newcommand{\Srand}{2.116337}
\title{\bfseries\LARGE Faster 2-Approximate All-Pairs Shortest Paths\\
  in Undirected Graphs with Polynomially Bounded\\
  Nonnegative Integer Weights}
\author{Zhendong Zhou\thanks{Institute for Interdisciplinary Information Sciences,
  Tsinghua University. \href{mailto:zhouzd21@mails.tsinghua.edu.cn}{\texttt{zhouzd21@mails.tsinghua.edu.cn}}}}
\date{}
\makeatletter
\renewcommand{\@maketitle}{%
  \begingroup\centering
    {\linespread{.9}\@title\par}\vskip .65em
    {\large\@author\par}
  \endgroup\vspace{-.4em}}
\makeatother

\begin{document}
\maketitle
\begin{abstract}
Given a graph $G$, the $2$-approximate all-pairs shortest paths
($2$-APASP) problem asks for distance estimates $\widehat d(u,v)$
such that $d_G(u,v)\le\widehat d(u,v)\le 2d_G(u,v)$ for every pair
of vertices $u,v$, where $d_G(u,v)$ is their shortest-path distance.

We give a deterministic $2$-APASP algorithm for $n$-vertex undirected
graphs with polynomially bounded nonnegative integer edge weights.
Its worst-case running time is $n^{2.146447+o(1)}$. More generally,
for every fixed $a\in[0,1]$, the running time is
$\widetilde O(n^{2+a}+n^{\omega(1,1-a,1)+o(1)})$, where
$\omega(1,r,1)$ is the exponent for multiplying an $n\times n^r$ matrix
by an $n^r\times n$ matrix.\footnote{The notation $\Ot$ suppresses
factors polylogarithmic in $n$.} For each $a$, this matches the dependence
on $n$ of the $(2+\varepsilon)$-approximation of
\papercite{Dory}{Dory et al.}, answering a question of
\papercite{SS}{Saggi and Sapir} for these weights.

Our randomized algorithm runs in $n^{2.116337+o(1)}$ time with high
probability. Every estimate it returns satisfies the stretch bound.
For the same weight range and rectangular matrix multiplication bounds,
the $2$-APASP algorithm of \papercite{SS}{Saggi and Sapir} runs in
$n^{2.171573+o(1)}$ time with high probability.
\end{abstract}

\section{Introduction}\label{sec:intro}

Let $G=(V,E,w)$ be an undirected graph with nonnegative edge weights,
and let $d_G(u,v)$ denote the shortest-path distance between $u$ and $v$.
In the $2$-approximate all-pairs shortest paths ($2$-APASP) problem,
the goal is to compute distance estimates $\widehat d(u,v)$ satisfying
\begin{equation}\label{eq:goal}
   d_G(u,v)\ \le\ \widehat d(u,v)\ \le\ 2d_G(u,v)
   \qquad\text{for every }u,v\in V .
\end{equation}
A reduction of \papercite{DHZ}{Dor, Halperin and Zwick} implies that approximating
all-pairs distances within any fixed factor below $2$ is at least as
hard as Boolean matrix multiplication, even on unweighted undirected
graphs. Under the bounds in \eqref{eq:mm}, \papercite[Theorem~1.1]{Dory}{Dory et~al.}
solve $2$-APASP on these graphs in $n^{2+o(1)}$ time with high probability.
\papercite[arXiv version, Section~3.1]{SY}{Saha and Ye} attain the same
bound in expectation.

For arbitrary nonnegative real edge weights, \papercite{CZ}{Cohen and Zwick}
gave a $2$-approximation in $\Ot(n^{3/2}\sqrt m)$ time on connected
undirected graphs with $m$ edges. \papercite{BK}{Baswana and Kavitha}
improved the bound to $\Ot(n^2+m\sqrt n)$ in expectation. Both bounds
are $\Ot(n^{5/2})$ on dense graphs.

For polynomially bounded nonnegative integer edge weights, rectangular
matrix multiplication yields faster algorithms on dense graphs.
\papercite{Dory}{Dory et al.} obtained a $(2+\varepsilon)$-approximation
for every fixed $\varepsilon>0$. \papercite[Algorithm~10]{SS}{Saggi and Sapir}
achieved stretch $2$ at the cost of a larger exponent of $n$.

Our first result answers a question of
\papercite[Question~3]{SS}{Saggi and Sapir} for this weight range.
For every value of the trade-off parameter, our deterministic algorithm
achieves stretch $2$ with the same dependence on $n$ as the
$(2+\varepsilon)$-approximation of \papercite{Dory}{Dory et al.}.

\begin{theorem}[Deterministic algorithm]\label{thm:det}
Let $G$ be an $n$-vertex undirected graph with integer edge weights in
$[0,n^C]$ for a fixed constant $C\ge 0$. For every fixed $a\in[0,1]$,
there is a deterministic algorithm that computes distance estimates
satisfying \eqref{eq:goal} in worst-case time
\[
   \Ot\!\left(n^{2+a}+n^{\omega(1,1-a,1)+o(1)}\right).
\]
In particular, the exponent of the running time is at most
$\SD=2.1464466094\ldots$.
\end{theorem}

\begin{theorem}[Randomized algorithm]\label{thm:rand}
For graphs as in \cref{thm:det}, there is a randomized algorithm that
computes distance estimates satisfying \eqref{eq:goal} in
$n^{\gamma_*+o(1)}$ time, both in expectation and with high probability,
where $\gamma_*=\tfrac{7+\sqrt2-\sqrt3-\sqrt6}{2}=2.1163365060\ldots$.
\end{theorem}

\paragraph{Our approach.}
Fix a shortest path and consider the edges missing from a sparse
subgraph. In the deterministic algorithm, the only difficult case is
a path with two missing edges. A detour through a nearby pivot may
already have twice the length of the path. We show how to subtract
offsets before rounding so that the rounding error vanishes in this
case. This lets us use a constant number of rectangular distance
products for all pairs.

In the randomized algorithm, we run a truncated search from each
vertex and full searches in the sparse auxiliary graph $K$ only from
pivots. Joining two walks at a pivot still suffices for two missing
edges. With one missing edge, we lose the guarantee of exact distances.
To handle this case, we relax the condition for a nonzero entry
of a Boolean matrix product. A short walk satisfying an order
constraint can take the place of a single edge. We explain the two
ideas in \cref{sec:idea}, prove the deterministic bound in
\cref{sec:det}, and develop the Boolean product in \cref{sec:boolean}
for use in the randomized algorithm in \cref{sec:rand}.

\subsection{Related work}

Let $\omega(x,y,z)$ denote the exponent for multiplying an $n^x\times n^y$
matrix by an $n^y\times n^z$ matrix. For the weights in \cref{thm:det},
\papercite[Theorem~1.2]{Dory}{Dory et al.} and
\papercite[Lemma~5.16]{SS}{Saggi and Sapir} give the following
high-probability running time bounds, respectively, for any fixed
$\varepsilon>0$ and $a\in[0,1]$.
\begin{align*}
  \text{Stretch }2+\varepsilon \qquad&
  \Ot\!\left(n^{2+a}+n^{\omega(1,1-a,1)+o(1)}\right),\\
  \text{Stretch }2 \qquad&
  \Ot\!\left(n^{2+a}+n^{a+\omega(1-a,1,1-a)+o(1)}\right).
\end{align*}
Here $r=1-a$ in the first bound. \Cref{tab:comparison} compares
the resulting exponents under the same matrix multiplication bounds.

By \eqref{eq:mm}, the exponent
$a+\omega(1-a,1,1-a)$ is at most $2+(1-a)^2/4$. Equating this bound
with $2+a$ gives $a=3-2\sqrt 2$. Our deterministic algorithm replaces
these matrix products by a constant number of min-plus products on
rounded entries, each with one dimension of size $\Ot(n^{1-a})$ and
the other two of size $n$. Our randomized algorithm further reduces
the number of shortest-path computations in the sparse graph.

\begin{table}[ht]
\centering\small
\caption{Running times for dense graphs with the weights in \cref{thm:det}.
For a pair at distance $d$, the second column bounds the distance estimate.
The exponents use \eqref{eq:mm} and omit $o(1)$ terms.}
\label{tab:comparison}
\begin{tabular*}{\linewidth}{@{\extracolsep{\fill}}llll@{}}
\toprule
Algorithm & Upper bound & Exponent & Time guarantee\\
\midrule
\papercite{BK}{Baswana--Kavitha} & $2d$ & $2.5$ & In expectation\\
\papercite{KRQV}{Kirkpatrick et al.} & $2d$ & $2.5$ & Worst case (deterministic)\\
\papercite{Dory}{Dory et al.} & $(2+\varepsilon)d$ & $2.1464466\ldots$ & With high probability\\
\papercite[Algorithm~10]{SS}{Saggi--Sapir} & $2d$ & $2.1715728\ldots$ & With high probability\\
\midrule
\Cref{thm:det} & $2d$ & $2.1464466\ldots$ & Worst case (deterministic)\\
\Cref{thm:rand} & $2d$ & $2.1163365\ldots$ & In expectation and with high probability\\
\bottomrule
\end{tabular*}
\end{table}

The $\Ot(n^2+m\sqrt n)$ bound remains useful on sparse graphs.
\papercite[Theorem~1]{AR}{Akav and Roditty} obtain it as the $k=2$
case of a family of combinatorial algorithms with stretch $3-2/k$.
\papercite[Theorem~5]{KRQV}{Kirkpatrick et al.} give a deterministic algorithm
with the same bound for stretch two.

For $(1+\varepsilon)$-APASP, \papercite{Zwick}{Zwick} gave an algorithm
based on square matrix multiplication.
\papercite{BKW}{Bringmann, K\"unnemann and W\k{e}grzycki} removed the
dependence on the ratio of the largest to the smallest positive edge
weight in undirected graphs.

Another line of work allows an additive error that depends on the
heaviest edges of a shortest path~\cite{RS,SS,SY}. For nonnegative
integer edge weights,
\papercite[Theorem~D.1]{SS}{Saggi and Sapir} give the bound
$(2+\varepsilon)d+W_2$ for $0<\varepsilon\le 1$, where $W_2$ is the
second largest edge weight on the path (zero for a path with fewer
than two edges). For a shortest path consisting of two unit-weight edges,
this bound is $5+2\varepsilon$, whereas stretch two requires an estimate
of at most four.

\section{Preliminaries and notation}\label{sec:tools}

We work in the standard word-RAM model with $\Theta(\log n)$-bit words.
A time bound holds \emph{with high probability} if it holds with
probability at least $1-n^{-c}$ for every fixed $c>0$, where the
implicit constant may depend on $c$.

\subsection{Preprocessing and shortest-path computations}\label{sec:preprocess}

We contract zero-weight edges as in
\papercite[Section~5, footnote~4]{SS}{Saggi and Sapir} and process
the connected components separately, returning $+\infty$ between
components. The time bounds sum over components, with logarithmic
factors and probability guarantees measured in the original number
of vertices.

Henceforth $G$ is a connected simple graph on $n\ge2$ vertices with
positive integer edge weights. Write $d(u,v)=d_G(u,v)$ and, for a
fixed pair $u,v$, let $d=d(u,v)$. Let $\pi$ be any shortest $u$--$v$ path, oriented from
$u$ to $v$. For vertices $x,y$ in this order on $\pi$, write $\pi[x,y]$
for the intervening subpath. We do not assume that shortest paths
are unique.

\paragraph{Pivots and the sparse graph.}
Both algorithms use shortest paths in a sparse auxiliary graph $K$ on
$V$ to estimate distances in $G$. They choose the set of pivots
$S\subseteq V$ differently but construct $K$ from $S$ in the same way.

Fix a nonempty $S\subseteq V$. We use the standard definitions of
pivots and balls~\cite{AR,BK,RS}. For each $x\in V$, let its pivot
$p(x)$ be a closest vertex in $S$, breaking ties according to a fixed
vertex order. Define the radius $R_x=d(x,S)=d(x,p(x))$ and the ball
$\operatorname{ball}(x,S)=\{y\in V:d(x,y)<R_x\}$.
A single run of Dijkstra's algorithm with all vertices of $S$ as
sources computes $p(x)$ and $R_x$ for all $x\in V$. By the triangle inequality,
\begin{equation}\label{eq:lip}
                       |R_x-R_y|\le d(x,y).
\end{equation}
Each vertex $x$ retains the edges incident to $x$ of weight less than
$R_x$. Taking the union over the endpoints gives the edge set
\begin{equation}\label{eq:filter}
            E_S=\{xy\in E:w(xy)<\max(R_x,R_y)\}.
\end{equation}
We call the edges in $E\setminus E_S$ \emph{missing edges}. To form
$K$, we augment $(V,E_S)$ with a shortcut of weight $R_x$ between
each $x$ and $p(x)$. If $p(x)=x$, this shortcut is the empty path.

The following property of $E_S$ is due to
\papercite{BK}{Baswana and Kavitha}
(see \papercite[Lemma~2]{AR}{Akav and Roditty}).
If $x\in\operatorname{ball}(u,S)$, then every shortest $u$--$x$
path lies in $(V,E_S)$. Indeed, orient such a path from $u$ to $x$.
For each edge $ij$ on it, \eqref{eq:lip} gives
$w(ij)\le d(u,x)-d(u,i)<R_u-d(u,i)\le R_i$.

\paragraph{Distance products.}
We write $D(u,v)$ for the $(u,v)$-entry of a distance matrix $D$ and
$\widehat D=(\widehat d(u,v))_{u,v\in V}$ for the matrix of distance
estimates. Let $W$ be the weighted adjacency matrix
of $G$, with zeros on the diagonal and $+\infty$ for nonadjacent
pairs. For compatible matrices $A,B$, their \emph{distance product}
(or min-plus product) is defined by
$(A\star B)_{ij}=\min_k(A_{ik}+B_{kj})$.
Let $\DK$ be the distance matrix of $K$. For a matrix $A$ with
columns indexed by $V$, define
\[
                  \Phi_K(A)=A\star \DK.
\]
We can compute $\Phi_K(A)$ without computing $\DK$ explicitly.
For each row of $A$, we run Dijkstra's algorithm on $K$ with the entries
of that row as initial distance labels. Each run computes one row of
$\Phi_K(A)$ in $\Ot(n+|E(K)|)$ time. Since $\DK$ is symmetric, transposition
also lets us compute $\DK\star A$. All initial labels in these applications
are nonnegative. We omit infinite terms when taking a minimum and set
the minimum of an empty set to $+\infty$.

\paragraph{Upper bounds on distances.}
Each shortcut represents a path of the same length in $G$, so
$\DK(u,v)\ge d(u,v)$. By the triangle inequality, a min-plus product
of two matrices of distance upper bounds again gives upper bounds.
This applies in particular to multiplication by $\DK$ on either side.
Since $\DK(u,u)=0$ for every $u$, such a multiplication can only improve
the estimates. Taking entrywise minima and transposing also preserve
the upper bound property.

\paragraph{Hitting sets.}
Given at most $n$ subsets of an $n$-element universe, each of size
at least $k$, we can deterministically find in $O(nk)$ time a
\emph{hitting set} of size $O((n/k)\log n)$, i.e., a set that
intersects each of the given subsets
(see \papercite[Lemma~9]{KRQV}{Kirkpatrick et al.}).

\subsection{Rectangular matrix multiplication and rounding}

Symmetry of the matrix
multiplication tensor allows us to permute its three arguments.
\papercite[Theorem~1.1]{Uzn}{Uzna\'nski} extended the polynomial
multiplication method of \papercite{OAI}{OpenAI} to rectangular matrices.
We use the following bound, stated for arbitrary fields by
\papercite[Theorem~1.2]{ABZ}{Amanov, van den Berg and Zuiddam}.
For $x\ge y\ge z\ge 0$,
\begin{equation}\label{eq:mm}
 \omega(x,y,z)\le
 \begin{cases}
     x+y, & z(x+y)\le xy,\\[2pt]
     (xy+xz+yz)^2/(4xyz), & z(x+y)>xy .
 \end{cases}
\end{equation}
In particular, $\omega(1,r,1)=2$ for $0\le r\le 1/2$ and
$\omega(1,r,1)\le 1+r+1/(4r)$ for $1/2\le r\le 1$.

These bounds also apply to Boolean matrix multiplication.
Indeed, we can multiply the two $0/1$ matrices over
the integers and replace each nonzero entry of the product by one.

\paragraph{Rounding signed entries.}
\papercite{Zwick}{Zwick} computes approximate distance products by
scaling and rounding nonnegative entries. Subtracting offsets can
make our entries negative. We round the signed entries of both matrices.
For each distinct pair of finite rounded values, one from each matrix,
we compute the Boolean product of the corresponding indicator matrices.
All finite values below have polynomial magnitude.

\begin{lemma}[Rounding signed integers]\label[lemma]{lem:grid}
Let $h$ be a fixed positive integer and $\eta=2^{-h}$. Set $g(0)=0$
and $g(+\infty)=+\infty$. For a nonzero integer $z$, define
\[
        e(z)=2^{\max\{0,\lfloor\log_2|z|\rfloor-h\}},
        \qquad g(z)=e(z)\left\lceil z/e(z)\right\rceil .
\]
Then $g$ is nondecreasing and idempotent. For every integer $z$,
\begin{equation}\label{eq:grid}
                    z\le g(z)\le z+\eta|z|.
\end{equation}
For any fixed $c>0$, $g$ takes only $O(\log n)$ distinct values on
the integers in $[-n^c,n^c]$.
\end{lemma}

\begin{proof}
For either sign, the rounding grid is uniform within each dyadic interval,
and the grids of adjacent intervals agree at their common endpoint.
Thus rounding up preserves order and fixes every grid point.
Rounding is exact at zero and wherever the grid spacing is one. Otherwise,
$0\le g(z)-z<e(z)\le\eta|z|$, proving \eqref{eq:grid}.

For $2^j\le |z|<2^{j+1}$, the grid spacing is at least $2^{j-h}$.
For each sign, the integers in this range therefore give at most
$2^h+1=O(1)$ distinct values of $g$. There are only $O(\log n)$
such ranges for $1\le |z|\le n^c$.
\end{proof}

\begin{corollary}[Rounded min-plus products]\label[corollary]{cor:rounded}
Let $A,B$ have polynomially bounded integer entries or $+\infty$.
We can compute $A\star_g B=g(A)\star g(B)$, where $g$ acts entrywise,
using $O(\log^2 n)$ Boolean products of the same dimensions and one
linear scan of the inputs and output per product.
\end{corollary}
\begin{proof}
By \cref{lem:grid}, each of $g(A)$ and $g(B)$ contains only $O(\log n)$
distinct finite values. For each such $\alpha$ in $g(A)$ and $\beta$ in $g(B)$,
the Boolean product of $[g(A)=\alpha]$ and $[g(B)=\beta]$ identifies
the entries for which $\alpha+\beta$ is a candidate. Taking the
entrywise minimum over these candidates gives $A\star_g B$.
\end{proof}

After subtracting offsets, upper bounds on the entries suffice to
bound the rounded sum, even when the entries are large and negative.

\begin{observation}\label[observation]{obs:offsets}
For any integers $z_1,\ldots,z_m$ and real numbers $U_i\ge z_i$,
\begin{equation}\label{eq:offsets}
  \sum_i z_i \ \le\ \sum_i g(z_i)
     \ \le\ \sum_i U_i+\eta\sum_i|U_i|.
\end{equation}
\end{observation}
\begin{proof}
This follows immediately from \cref{lem:grid} and the monotonicity
of $x\mapsto x+\eta|x|$.
\end{proof}

\subsection{Distance estimates via pivots}

Suppose $|S|=\Ot(n^r)$. We use the deterministic approximate multi-source
shortest paths algorithm of \papercite[Theorem~5]{EN}{Elkin and Neiman}
with approximation parameter $1/20$ to estimate all distances in
$S\times V$. For any fixed integer $\kappa\ge 1$, the running time is
\begin{equation}\label{eq:mssp}
     \Ot\!\left(n^{\omega(1,r,1)+o(1)}+|E|n^{1/\kappa}\right).
\end{equation}
As in \papercite[Algorithm~7]{SS}{Saggi and Sapir}, we round each
estimate down to an integer. Since the true distances are integral,
the resulting matrix $\Dapprox$ satisfies
$d(p,u)\le \Dapprox(p,u)\le(21/20)d(p,u)$. To approximate a path
passing close to $S$, we minimize over an intermediate vertex in $S$.
Both algorithms compute
\begin{equation}\label{eq:far}
                    \Dvia=\Dapprox^\T\star_g \Dapprox.
\end{equation}

\begin{lemma}\label[lemma]{lem:light}
For $\eta\le 1/32$, we have $\Dvia(u,v)\ge d(u,v)$ for every pair $u,v$.
If a shortest $u$--$v$ path contains a missing edge of weight at most
$d/3$, then $\Dvia(u,v)\le 2d$. In particular, this holds whenever the
path contains at least three missing edges.
\end{lemma}
\begin{proof}
For each $p\in S$, the sum $g(\Dapprox(p,u))+g(\Dapprox(p,v))$ is at least
$d(u,p)+d(p,v)\ge d(u,v)$. For the upper bound, let $x$ be an endpoint
of a missing edge of weight at most $d/3$ on the path. By
\eqref{eq:filter}, $R_x\le d/3$. A detour from $x$ to $p(x)$ and back
adds $2R_x$ to the path length. Hence the term for $p(x)$ is at most
$(33/32)(21/20)(d+2R_x)\le (33/32)(21/20)(5d/3)<2d$
for $d>0$. Among any three missing edges on the path, at least one
has weight at most $d/3$.
\end{proof}

\subsection{Notation for shortest paths}\label{sec:paths}

\begin{figure}[ht]
\centering
\begin{tikzpicture}[x=1cm,y=1cm,font=\small,
    kept/.style={semithick},omit/.style={semithick,dashed}]
  \draw[kept] (0,0)--(1.05,0) (2.25,0)--(3.50,0) (4.7,0)--(5.75,0);
  \draw[omit] (1.05,0)--node[above]{$w_1$}(2.25,0)
              (3.5,0)--node[above]{$w_2$}(4.7,0);
  \foreach \i/\name in {0/u,1.05/x,2.25/y,3.50/{y'},4.7/z,5.75/v}
    \fill (\i,0) circle (1.7pt) node[below=2pt]{$\name$};
  \node at (0.525,0.25) {$A_0$};
  \node at (2.875,0.25) {$B$};
  \node at (5.225,0.25) {$C_0$};
  \node at (2.875,-0.96) {(a) Two missing edges};
  \begin{scope}[xshift=8cm]
  \draw[kept] (0,0)--node[above]{$a$}(2,0)
            (3.45,0)--node[above]{$c$}(5,0);
  \draw[omit] (2,0)--node[above]{$w$}(3.45,0);
  \foreach \i/\name in {0/u,2/x,3.45/y,5/v}
    \fill (\i,0) circle (1.7pt) node[below=2pt]{$\name$};
  \node at (2.5,-0.96) {(b) One missing edge};
  \end{scope}
\end{tikzpicture}
\caption{The two path decompositions used in the proofs.
Each dashed line is a missing edge. Solid segments are subpaths of
retained edges and may have length zero.}
\label{fig:paths}
\end{figure}
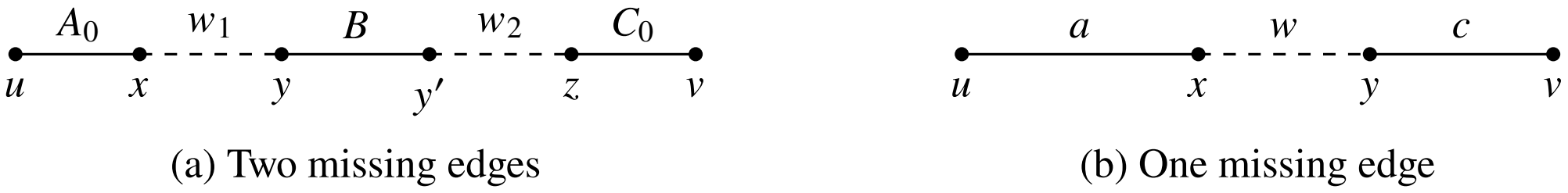

By \cref{lem:light}, only paths with at most two missing edges require
further analysis. \Cref{fig:paths} fixes our notation for these paths.
We choose $\pi$ only in the analysis. The algorithms need neither
$\pi$ nor the identities of its missing edges.

\paragraph{Two missing edges.}
Let $xy$ and $y'z$ be the two missing edges in order from $u$ to $v$,
with weights $w_1,w_2$. Let $A_0,B,C_0$ be the lengths of
$\pi[u,x]$, $\pi[y,y']$ and $\pi[z,v]$, respectively. Both algorithms use the pivot of
an endpoint of minimum radius. Set $t=\min(R_x,R_y,R_{y'},R_z)$.
The detour to this pivot and back adds $2t$, leaving slack
\begin{equation}\label{eq:two}
    \Delta=d-2t=A_0+B+C_0+(w_1-t)+(w_2-t).
\end{equation}
By \eqref{eq:filter}, the weight of each missing edge is at least
the larger of the radii of its two endpoints. Thus every summand in
\eqref{eq:two} is nonnegative, so neither $w_1-t$ nor $w_2-t$ exceeds
$\Delta$. It follows that
\[
   R_x,R_y\in[t,w_1]\subseteq[t,t+\Delta],
   \qquad R_{y'},R_z\in[t,w_2]\subseteq[t,t+\Delta].
\]
The two endpoints of the path satisfy $|R_u-t|,|R_v-t|\le\Delta$.
For instance, \eqref{eq:lip} gives $-A_0\le R_u-t\le A_0+w_1-t$.

\paragraph{One missing edge.}
For a single missing edge $xy$, write $a=d(u,x)$, $w=w(xy)$ and
$c=d(y,v)$, so $d=a+w+c$. If $a+c\ge2w$, then $w\le d/3$ and
\cref{lem:light} applies. Thus in the analysis of this case we may
assume $a+c\le2w$.

\section{Technical overview}\label{sec:idea}

In the $2$-APASP algorithm of \papercite[Algorithm~10]{SS}{Saggi and Sapir},
the critical case is a shortest path with \emph{two missing edges}.
A detour through a pivot may already have length $2d$, leaving no room
for rounding. By subtracting suitable offsets before rounding, we obtain
a deterministic $2$-approximation in $n^{2.146447+o(1)}$ time,
matching the running time of the
$(2+\varepsilon)$-approximation of \papercite{Dory}{Dory et al.}.

The next bottleneck is computing exact distances for paths with
\emph{one missing edge}. We replace this computation by
combining local distances, estimates via pivots and a new form of
Boolean matrix multiplication with detour witnesses. We use randomness
only to sample columns in the final stage of this multiplication.
The resulting randomized algorithm runs in $n^{\Srand+o(1)}$ time with high probability.

\subsection{Two missing edges in the deterministic algorithm}

For a parameter $k$, we choose $\Ot(n/k)$ pivots so that $K$ has
$O(nk)$ edges. We use Dijkstra's algorithm to compute
$\Done=\DK\star W\star\DK$ in $\Ot(n^2 k)$ time. If $\pi$ has at most
one missing edge, $\Done(u,v)=d$. If it has at least three, one has
weight at most $d/3$ and $\Dvia$ suffices (\cref{lem:light}).

For two missing edges, $\Done\star\Done$ would give the exact distance,
but this product is square. We detour through the pivot of the vertex
of minimum radius $t$ among $x,y,y',z$ in \cref{fig:paths}(a).
We can then split the walk between the missing edges and use $\Done$
for both parts, with one dimension of each product restricted to $|S|$
(\cref{fig:split}). We recover the prefix and suffix exactly in $K$.
On $\pi[x,z]$ the slack for rounding is $\Delta_*=d(x,z)-2t$.
It vanishes when the missing edges are consecutive and both have weight $t$.

\papercite[Algorithms~8--10]{SS}{Saggi and Sapir} subtract offsets
chosen for groups of vertices before rounding. We choose offsets
for individual rows, columns and summation indices. They cancel
for every intermediate vertex. For the split above, the shifted terms
have upper bounds of magnitude $O(\Delta_*)$, so rounding adds only
$O(\eta\Delta_*)$ to the bound (\cref{obs:offsets}). Balancing the
cost of the products against $\Ot(n^2 k)$ gives \cref{thm:det}.

\subsection{One missing edge in the randomized algorithm}

We choose $\Ot(n/q)$ pivots so that each vertex has a pivot among
its $q$ nearest vertices. Computing $\Done$ would now take
$\Ot(n^2 q)$ time. We run full searches in $K$ only from pivots,
at a total cost of $\Ot(n^2)$ since $K$ has $O(nq)$ edges.
If $\pi$ has no missing edges, it lies in $K$, where we run the
deterministic $2$-APASP algorithm of \papercite[Theorem~5]{KRQV}{Kirkpatrick et al.}.
For two missing edges we choose the pivot as before and build
both parts of the walk from it (\cref{lem:twoRand}).

\paragraph{Local distances.}
Suppose $xy$ is the only missing edge, as in \cref{fig:paths}(b).
We compute exact distances for all \emph{local pairs} $(u,x)$,
those with $u=x$ or $d(u,x)<\max\{R_u,R_x\}$. If $(u,x)$ is nonlocal,
the prefix has length at least $\max\{R_u,R_x\}$ and thus plays the
role of a second missing edge in the analysis (\cref{lem:nonlocal}).
The same argument applies to $(v,y)$ by symmetry.

If both pairs are local, we know the prefix and suffix lengths.
Scanning all $y$ for each of the $O(nq)$ local pairs $(u,x)$ would
take $O(n^2 q)$ time. We avoid this cost with the Boolean product
of \cref{sec:boolean}.

\paragraph{Detour witnesses.}
We group prefixes, edges and suffixes by their rounded values. For
one class of each type, let $A,B,C$ be the respective Boolean indicator
matrices. Then $(ABC^\T)_{uv}=1$ if and only if there exist $x,y$
with $A_{ux}=B_{xy}=C_{vy}=1$. We need to cover every such pair
$(u,v)$, but we can also include pairs reached by a short detour in
either the prefix or the suffix (\cref{fig:walks}).

We first cover the ones of $AB$. A direct witness for $(AB)_{uy}=1$
is a vertex $x$ with $A_{ux}=B_{xy}=1$. Now suppose rows $u$ and
$u'$ share a neighbor $z$ in the bipartite graph of $A$. Even if
$A_{ux}=0$, we can reach $x$ via $u,z,u',x$ whenever $A_{u'x}=1$.
If $B_{xy}=1$, the walk $u,z,u',x,y$ gives a \emph{detour witness}
for $(u,y)$. We order the columns of $A$ by increasing radius,
breaking ties by vertex index. Requiring $z$ to come no later than
$x$ ensures that $R_z\le R_x$, as needed in the rounding analysis.

\paragraph{Covering the Boolean product.}
All rows adjacent to $z$ can reach the same columns $y$ by detours
through $z$, giving a rectangle of entries to cover at once. We use
a greedy hitting set to group high-degree rows of $A$ by a common
neighbor. This reduces the row degrees enough to count common
neighbors of pairs of columns efficiently.

Each $B_{xy}=1$ gives $\deg(x)$ walks $u,x,y$. We group columns
by degree within a factor of two. In one pass per group, we collect
for each $z$ the columns $x$ no earlier than $z$ that share many
neighbors with it. If the total overlap is large, we cover it by one rectangle.

We then sample columns in the group. If a sampled $x'$ follows $x$
in the radius order, shares a neighbor $u'$ with $x$ and satisfies
$B_{x'y}=1$, we can replace $u,x,y$ by $u,x,u',x',y$. If many such
columns exist, we are likely to hit one. Otherwise the overlap bound
limits the number of remaining walks. We count them and resample if
there are too many, so sampling affects only the running time.

We extend each rectangle by $C^\T$ without a second detour. The walks
we enumerate directly use no detour, so we can reverse the procedure
and allow a detour in the suffix.

\paragraph{Bounding the length of a detour.}
Orient $\pi$ so that $a\ge c$. Replacing the suffix by three steps
of length at most $c$ adds at most $2c\le d$. For the prefix, the
analogous bound $2a$ may exceed $d$. We therefore also consider
detours through $p(x)$ and $p(v)$. The best of the three bounds
before rounding is $d+2\min(a,R_x,R_v)$. This argument ignores rounding
errors, which we analyze in detail in \cref{sec:margin}.
For $p(x)$ the offset in the left
factor depends on $R_v$. Sorting targets by radius ensures that each
rounded entry changes only $O(\log n)$ times. We multiply in blocks
and scan an entry separately only in blocks where its value changes
(\cref{sec:block}). Balancing these costs with those of
the Boolean products gives \cref{thm:rand}.

\section{The deterministic algorithm}\label{sec:det}

To prove \cref{thm:det}, we first compute distances allowing one edge
outside a sparse subgraph. Splitting a shortest path between two
missing edges would then give its exact length, but finding the best
split for all pairs calls for a square min-plus product. We show how
a detour through a pivot lets us use rectangular products instead.
The algorithm takes an integer parameter $1\le k\le n$.

\subsection{Pivots and the auxiliary graph}

We choose $S$ so that each vertex has fewer than $k$ incident
edges lighter than its distance to $S$.
For each vertex $x$ of degree at least $k$, let $N_k(x)$ consist of
the neighbors joined to $x$ by its $k$ lightest edges, breaking ties
arbitrarily. Following \papercite{CZ}{Cohen and Zwick}
(see also \papercite{Berman}{Berman and Kasiviswanathan}), we use the
greedy hitting set algorithm to find a set $S\subseteq V$ of size
$\Ot(n/k)$ that meets every $N_k(x)$. If no vertex has degree at
least $k$, we take any singleton for $S$.

For each $x\in V$, choose a closest vertex $p(x)\in S$ in $G$ as
its \emph{pivot}, breaking ties by a fixed vertex order. One run of
Dijkstra's algorithm on $G$ from $S$ gives all pivots and their
corresponding radii $R_x=d(x,S)=d(x,p(x))$.

We retain an edge if its weight is strictly below the radius of
at least one endpoint. This gives
\[
              E_S=\{xy\in E:w(xy)<\max\{R_x,R_y\}\}.
\]
An edge $xy\in E$ is \emph{missing} if $w(xy)\ge\max\{R_x,R_y\}$.
We obtain $K$ by adding to $(V,E_S)$ an undirected shortcut $xp(x)$
of weight $R_x$ for each $x\notin S$.
For $x\in S$ the shortcut is the empty path at $x$.

If $\deg(x)\ge k$, take any $s\in S\cap N_k(x)$. Even if $p(x)\ne s$,
we have $R_x\le d(x,s)\le w(xs)$, at most the weight of the $k$th
lightest edge at $x$. Thus fewer than $k$ edges have weight below
$R_x$, which also holds when $\deg(x)<k$. Counting these edges at
each vertex before taking the union gives $|E_S|\le n(k-1)$ and
$|E(K)|\le nk$.

\subsection{Two basic distance estimates}

Fix a shortest $u$--$v$ path $\pi$ of length $d=d(u,v)$ for the
analysis. We compute both estimates below for all pairs, without
knowing which edges of $\pi$ are missing.

\paragraph{At most one missing edge.}
To allow one edge of $G$ anywhere along a walk in $K$, we compute
\begin{equation}\label{eq:d0}
                               \Done=\DK\star W\star \DK.
\end{equation}
Every finite term represents a walk in $G$, so $\Done(u,v)\ge d$.
If $xy$ is the only missing edge of $\pi$, then
$\DK(u,x)+W(x,y)+\DK(y,v)=d$. If none is missing, use $W(u,u)=0$.
Computing $F=\Phi_K(W)$ and then $\Done=\Phi_K(F^\T)^\T$ takes two
rounds of $n$ searches in $K$, in $\Ot(n^2k)$ time.

\paragraph{Three or more missing edges.}
Among any three missing edges of $\pi$, one has weight at most $d/3$.
At either endpoint $x$ we have $R_x\le d/3$, so a detour to $p(x)$
and back gives a walk of length at most $5d/3$.

We run the algorithm of \papercite[Theorem~5]{EN}{Elkin and Neiman}
on $G$ with sources $S$ and approximation parameter $1/20$.
Rounding down gives integer estimates
$d(p,u)\le\Dapprox(p,u)\le(21/20)d(p,u)$.
Throughout this section we use the upward rounding function $g$ of
\cref{lem:grid} with $h=5$, so $z\le g(z)\le z+\eta|z|$ for $\eta=1/32$.
We compute the rounded min-plus product
\[
     \Dvia(u,v)=\min_{p\in S}
           \{g(\Dapprox(p,u))+g(\Dapprox(p,v))\}.
\]
The term for $p(x)$ is at most $(1+\eta)(21/20)(5d/3)\le2d$
by \cref{lem:light}.

\subsection{Shortest paths with two missing edges}

Suppose the only missing edges of $\pi$ are $xy$ and $y'z$, in that
order, with weights $w_1$ and $w_2$. Write $A_0,B,C_0$ for the
lengths of the retained subpaths from $u$ to $x$, from $y$ to $y'$
and from $z$ to $v$, respectively (\cref{fig:paths}(a)). We allow $y=y'$ and $B=0$.
Since the prefix and suffix lie in $K$, it suffices to approximate
the length $d_*=w_1+B+w_2$ of $\pi[x,z]$.

Splitting at $y$ gives $\Done(x,y)+\Done(y,z)=d_*$. To reduce
one dimension of $\Done\star\Done$ from $n$ to $|S|$, we detour
through a pivot and use it as either the starting vertex or the
split vertex of the product.

\begin{figure}[ht]
\centering
\begin{tikzpicture}[font=\small,x=1cm,y=1cm,semithick]
  \foreach \start/\pivot/\split/\case in {0/0/1.65/1,7.3/1.65/1.65/2}{
    \begin{scope}[xshift=\start cm]
      \draw[dashed] (0,0)--node[above]{$w_1$}(1.65,0)
           (3.15,0)--node[above]{$w_2$}(4.8,0);
      \draw (1.65,0)--node[above]{$B$}(3.15,0);
      \draw (\pivot,0)--node[left]{$t$}(\pivot,1.05);
      \foreach \pos/\lab in {0/x,1.65/y,3.15/{y'},4.8/z}
        \fill (\pos,0) circle (1.6pt) node[below=2pt]{$\lab$};
      \fill (\pivot,1.05) circle (1.6pt);
      \ifnum\case=1
        \node[above] at (\pivot,1.05) {$p(x)$};
        \draw (\split,0) circle (3.8pt);
        \node at (2.4,-.91) {(a) $\Tout$ splits at $y$};
      \else
        \node[above] at (\pivot,1.05) {$p(y)$};
        \draw (\split,1.05) circle (3.8pt);
        \node at (2.4,-.91) {(b) $\Tin$ splits at $p(y)$};
      \fi
    \end{scope}
  }
\end{tikzpicture}
\caption{Each walk traverses the vertical edge twice and splits at
the circled vertex. In (a) we use $\Done(p(x),y)$ and $\Done(y,z)$
after the initial shortcut. In (b) we use $\Done(x,p(y))$ and $\Done(p(y),z)$.}
\label{fig:split}
\end{figure}
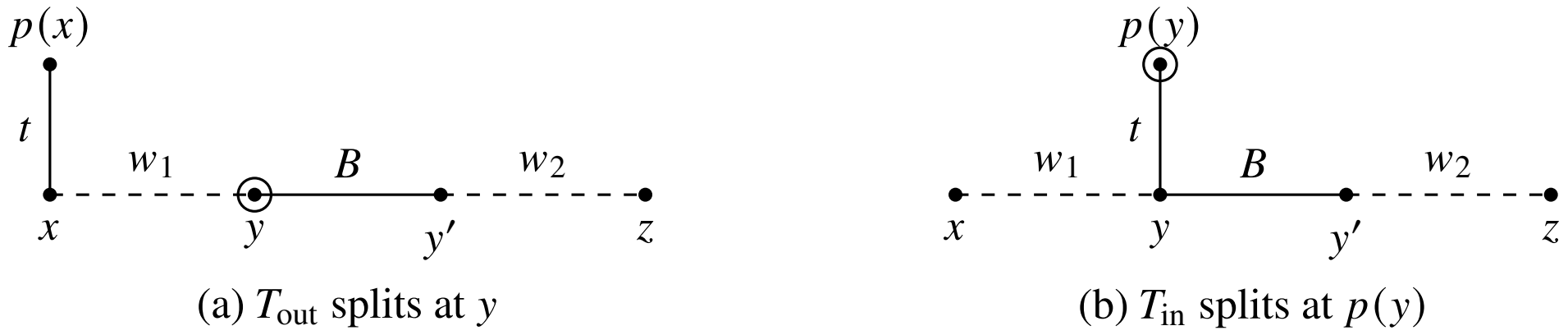

Call $x,z$ the \emph{outer} endpoints of the missing edges and
$y,y'$ the \emph{inner} endpoints. Set $t=\min\{R_x,R_y,R_{y'},R_z\}$
and detour through the pivot of an endpoint of radius $t$.
Up to reversal, there are two cases
(\cref{fig:split}). If $R_x=t$, we take the shortcut to $p(x)$ and
split the rest of the walk at $y$. The first part now starts in $S$.
If $R_y=t$, we split at $p(y)$ itself, so the intermediate vertex
lies in $S$. In both cases each part uses just one missing edge.

To choose the offsets, consider the tight case $w_1=w_2=t$ and $B=0$.
All four radii equal $t$. In (a) the two parts after the initial
shortcut have lengths $2t$ and $t$. Transferring $2R_y$ from the first
term to the second changes their upper bounds to $0$ and $3t$.
Subtracting $3R_z$ from the second term makes both bounds zero.
In (b) both parts have length $2t$, so we subtract $2R_x$ and $2R_z$.

The algorithm evaluates both products for all $x,z$. Minimizing
over $j$ or $p$ removes the need to know the split vertex.
\begin{align}
 \Tout(x,z)&=R_x+3R_z+\min_{j\in V}\bigl\{
     g(\Done(p(x),j)-2R_j)+g(\Done(j,z)+2R_j-3R_z)\bigr\},
       \label{eq:outer}\\
 \Tin(x,z)&=2R_x+2R_z+\min_{p\in S}\bigl\{
     g(\Done(x,p)-2R_x)+g(\Done(p,z)-2R_z)\bigr\}.
       \label{eq:inner}
\end{align}
In \eqref{eq:outer} we compute only $|S|$ rows. For $\Tout(x,z)$ we
read entry $(p(x),z)$ of the product and add $R_x+3R_z$. In
\eqref{eq:inner} the inner dimension is $|S|$.

To include the prefix and suffix without knowing $x,z$, we compute
\begin{equation}\label{eq:detout}
      \widehat D=\DK\star \min\{\Done,\Dvia,\Tout,\Tout^\T,\Tin\}\star \DK,
\end{equation}
where the minimum is entrywise. As in \eqref{eq:d0}, two rounds of
Dijkstra's algorithm suffice for the products with $\DK$.
For every $j$ or $p$, the offsets cancel before rounding, leaving
the two walk lengths and, in $\Tout$, the initial shortcut.
Rounding up thus preserves distance upper bounds. It remains to show
that the error fits within the slack left by the detour.

\begin{lemma}\label[lemma]{lem:detcore}
Suppose the first and last edges of a shortest $x$--$z$ path are its
only two missing edges. Then the minimum of $\Tout,\Tout^\T,\Tin$ at
$(x,z)$ is at most $2d(x,z)$.
\end{lemma}
\begin{proof}
The detour adds $2t$ to $d_*=d(x,z)$, leaving slack
$\Delta_* = d_*-2t=(w_1-t)+B+(w_2-t)$ on $\pi[x,z]$.
Since $xy$ and $y'z$ are missing, $R_x,R_y\in[t,w_1]$ and
$R_{y'},R_z\in[t,w_2]$. Thus each summand of $\Delta_*$ is nonnegative.

\emph{Minimum radius at an outer endpoint.}
Reversing the path if necessary, we may assume $R_x=t$. Consider the term
$j=y$ in \eqref{eq:outer}. We have $\Done(p(x),y)\le t+w_1$ by taking
the shortcut from $p(x)$ to $x$ and then the edge $xy$. Similarly,
$\Done(y,z)\le B+w_2$ by following the path from $y$ to $y'$ and then
taking $y'z$. Thus the two arguments of $g$ are bounded above by
\[
  (w_1-t)-2(R_y-t),\qquad
  B+(w_2-t)+2(R_y-t)-3(R_z-t).
\]
The first bound has magnitude at most $2\Delta_*$. In the second,
the positive terms sum to at most $B+(w_2-t)+2(w_1-t)\le2\Delta_*$,
and $3(R_z-t)\le3\Delta_*$. By \cref{obs:offsets},
$\Tout(x,z)\le d_*+2t+5\eta\Delta_*$.
The reverse orientation is covered by $\Tout^\T$.

\emph{Minimum radius at an inner endpoint.}
By symmetry, assume $R_y=t$ and take $p=p(y)$ in \eqref{eq:inner}.
From $p$ we can reach either endpoint by taking the shortcut to $y$
and following the corresponding subpath, which has one missing edge.
The two arguments of $g$ are therefore bounded above by
\[
    (w_1-t)-2(R_x-t),\qquad B+(w_2-t)-2(R_z-t).
\]
Both bounds have absolute value at most $2\Delta_*$, so
$\Tin(x,z)\le d_*+2t+4\eta\Delta_*$. In both cases, $5\eta\le1$ and
$d_*+2t=2d_*-\Delta_*$ give the desired inequality, even for $\Delta_*=0$.
\end{proof}

\subsection{Correctness and running time}

\begin{proof}[Proof of \cref{thm:det}]
\emph{Correctness.}
Every matrix in the minimum in \eqref{eq:detout} bounds distances
from above. Multiplication by $\DK$ preserves this property and can
only decrease the estimates. If $\pi$ has at most one missing edge,
$\Done(u,v)=d$. If it has at least three, \cref{lem:light} gives
$\Dvia(u,v)\le 2d$. With exactly two, \cref{lem:detcore} gives an
estimate of at most $2d_*$ for $\pi[x,z]$, where $d_*=d(x,z)$.
Taking $x,z$ as the two intermediate vertices in \eqref{eq:detout}
gives at most $A_0+2d_*+C_0=d+d_*\le2d$.

\emph{Running time.}
Set $k=\lceil n^a\rceil$ for $0\le a\le1$. Computing the pivots and
constructing $K$ take $\Ot(n^2)$ time. Since $K$ has at most $nk$
edges, the $O(n)$ searches in \eqref{eq:d0} and \eqref{eq:detout}
take $\Ot(n^2k)=\Ot(n^{2+a})$ time in total.

By \cref{cor:rounded}, computing $\Dvia,\Tout,\Tin$ requires
$O(\log^2 n)$ Boolean products with dimensions given by permutations
of $(n,n,|S|)$. Since $|S|=\Ot(n^{1-a})$, these products take
$n^{\omega(1,1-a,1)+o(1)}$ time. For distances from $S$, take $r=1-a$
and let $\kappa$ grow slowly with $n$ as in
\papercite[after Theorem~5]{EN}{Elkin and Neiman}. The matrix multiplication
overhead is then $(20\kappa)^{O(\kappa)}=n^{o(1)}$, and $|E|n^{1/\kappa}\le n^{2+o(1)}$.

For $0\le a\le1/2$, balancing the cost of the searches in $K$
against the rectangular multiplication bound in \eqref{eq:mm} gives
\[
                 2+a=2-a+\frac{1}{4(1-a)}.
\]
The smaller root $a=(1-1/\sqrt 2)/2$ gives the exponent $\SD$.
\end{proof}

\pagebreak[3]
\section{Randomized Boolean matrix multiplication with detour witnesses}
\label{sec:boolean}

In \cref{sec:local} we encode local prefixes, edges and local suffixes
by Boolean matrices $A,B,C$. Their product $ABC^\T$ tells us which
pairs can be joined by an edge between two such subpaths.

\begin{figure}[ht]
\centering
\begin{tikzpicture}[x=1.58cm,y=1.25cm,font=\small,
  a/.style={semithick},mid/.style={semithick,dashed},
  c/.style={semithick}]
  \foreach \j/\l in {1/{M_L},0/{M_R}}{
   \node[anchor=east] at (-.6,\j) {$\l$};
   \foreach \x in {0,...,5}{\fill (\x,\j) circle (1.6pt);}
  }
  \foreach \x/\lab in {0/u,1/z,2/{u'},3/x,4/y,5/v}
     \node[below=2pt] at (\x,1) {$\lab$};
  \foreach \x/\lab in {0/u,1/x,2/y,3/{v'},4/{y'},5/v}
     \node[below=2pt] at (\x,0) {$\lab$};
  \draw[a] (0,1)--node[above]{$A$}(1,1)--node[above]{$A^\T$}(2,1)
        --node[above]{$A$}(3,1);
  \draw[mid] (3,1)--node[above]{$B$}(4,1);
  \draw[c] (4,1)--node[above]{$C^\T$}(5,1);
  \draw[a] (0,0)--node[above]{$A$}(1,0);
  \draw[mid] (1,0)--node[above]{$B$}(2,0);
  \draw[c] (2,0)--node[above]{$C^\T$}(3,0)--node[above]{$C$}(4,0)
         --node[above]{$C^\T$}(5,0);
  \node[anchor=west] at (5.5,1) {$z\preceq x$};
\end{tikzpicture}
\caption{Walks certifying entries of $M_L$ and $M_R$. Each uses one
edge of $B$ (dashed). The upper walk may detour in $A$, subject to
$z\preceq x$. The lower walk may detour in $C$ with $y'\preceq_Y y$.
Any total order on $Y$ suffices since the stretch analysis does not
use it. A direct edge can be traversed three times, alternating directions.}
\label{fig:walks}
\end{figure}
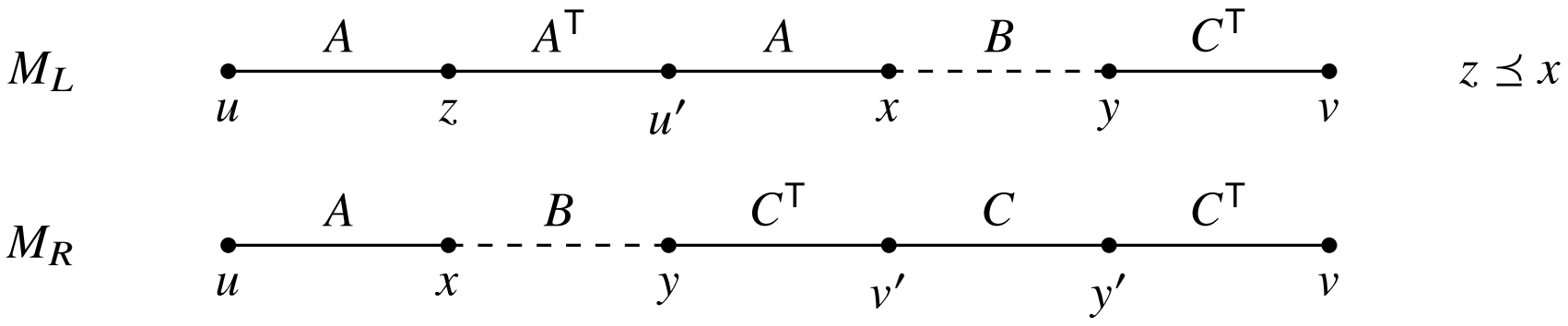

We cover all nonzero entries of $ABC^\T$ and allow additional pairs
reachable by a detour in the prefix or the suffix. The distance
estimate depends on which side takes the detour. We therefore
return two matrices $M_L,M_R$, one for each type of walk in
\cref{fig:walks}.

We view $A,B,C^\T$ as the adjacency matrices between consecutive layers
of a four-layer graph with vertex sets $U,X,Y,V$, each of size at most
$n$. We fix a total order $\preceq$ on $X$. Products are Boolean,
$\vee$ denotes entrywise disjunction and inequalities are entrywise.

We first consider $AB$. A \emph{witness} for $(AB)_{uy}=1$ is an index $x\in X$
with $A_{ux}=B_{xy}=1$~\cite{AGMN}. We call such a witness
\emph{direct}. In the bipartite graph of $A$, we allow the edge
$ux$ to be replaced by a three-edge walk $u,z,u',x$. To bound the
length of the corresponding detour in the weighted graph, we impose
an order on its two vertices in $X$.

Define $\ordp(A,B)_{uy}=1$ if
and only if there exist $z,x\in X$ and $u'\in U$ such that
\begin{equation}\label{eq:walk}
           A_{uz}A_{u'z}A_{u'x}B_{xy}=1,\qquad z\preceq x.
\end{equation}
We call the triple $(z,u',x)$ a \emph{detour witness} for $(u,y)$
in $\ordp(A,B)$. A direct witness $x$ gives the triple $(x,u,x)$,
so $AB\le\ordp(A,B)$. The converse need not hold. We must cover
all the ones in $AB$, but we may set an additional entry to one
if it has a detour witness. We do not need to output the witnesses.

\subsection{Computing a product with detour witnesses}

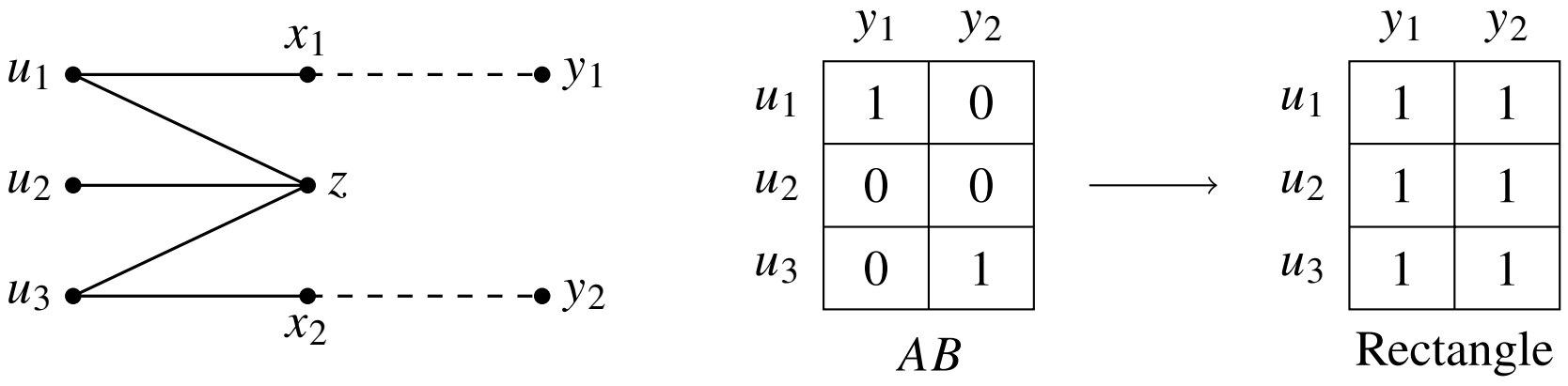
\begin{figure}[ht]
\centering
\begin{tikzpicture}[x=1cm,y=.78cm,font=\small]
  \draw[semithick] (0,1)--(1.65,1) (0,-1)--(1.65,-1);
  \foreach \i/\h in {1/1,2/0,3/-1}{
    \draw[semithick] (0,\h)--(1.65,0);
    \fill (0,\h) circle(1.65pt) node[left] {$u_{\i}$};
  }
  \fill (1.65,0) circle(1.65pt) node[right] {$z$};
  \foreach \i/\h/\pos in {1/1/above,2/-1/below}{
    \draw[semithick,dashed] (1.65,\h)--(3.3,\h);
    \fill (1.65,\h) circle(1.65pt) node[\pos] {$x_{\i}$};
    \fill (3.3,\h) circle(1.65pt) node[right] {$y_{\i}$};
  }
  \foreach \a/\head in {5.65/{AB},9.35/{\text{Rectangle}}}{
    \begin{scope}[xshift=\a cm]
    \draw (-.37,-1.12) rectangle (1.11,1.12);
    \draw[thin] (.37,-1.12)--(.37,1.12)
       (-.37,.375)--(1.11,.375) (-.37,-.375)--(1.11,-.375);
    \node at (0,1.43) {$y_1$};
    \node at (.74,1.43) {$y_2$};
    \foreach \i/\h in {1/.75,2/0,3/-.75}
        \node[anchor=east] at (-.39,\h) {$u_{\i}$};
    \node at (.37,-1.52) {$\head$};
    \end{scope}
  }
  \foreach \h/\l/\r in {.75/1/0,0/0/0,-.75/0/1}{
    \node at (5.65,\h) {$\l$}; \node at (6.39,\h) {$\r$};
    \node at (9.35,\h) {$1$}; \node at (10.09,\h) {$1$};
  }
  \draw[->] (7.15,0)--(8.05,0);
\end{tikzpicture}
\caption{A rectangle for $J=\{x_1,x_2\}$ with $z\preceq x_1,x_2$.
Solid edges belong to $A$ and dashed edges to $B$. Only two entries
have direct witnesses, but all six have detour witnesses. For example,
$u_2,z,u_1,x_1,y_1$ certifies $(u_2,y_1)$.}
\label{fig:rectangle}
\end{figure}

The benefit of allowing a detour is that we can cover many entries
at once. Let $N(z)$ be the row neighbors of column $z$ in $A$ and
let $N_B(x)=\{y:B_{xy}=1\}$. Suppose every $x$ in a set $J$ satisfies
$z\preceq x$ and shares a row neighbor with $z$. Then we may cover the
entire rectangle
\begin{equation}\label{eq:rectangle}
                 N(z)\times\bigcup_{x\in J}N_B(x).
\end{equation}
Indeed, for $u\in N(z)$ and $y\in N_B(x)$ with $x\in J$, any common
neighbor $u'$ of $z$ and $x$ gives the walk $u,z,u',x,y$
(\cref{fig:rectangle}).

We use rectangles to cover nonzero entries of $AB$ in groups and
enumerate the remaining direct witnesses one by one. We mark the
union of the rectangles in $P$ and the entries found by enumeration
in $F$. An entry may be marked in both. Every mark in $F$ has a direct
witness, whereas a mark in $P$ may require a detour in $A$.
In \cref{sec:mixed} we use this distinction to extend the product by
$C^\T$ while allowing a detour on at most one side.

\begin{lemma}[Detour witnesses with an order constraint]\label[lemma]{lem:ordered}
Fix $0<\lambda<1/2$, and let $k=\lceil n^\lambda\rceil$ and $T=k^2$.
A randomized algorithm computes Boolean matrices $F,P$ indexed by
$U\times Y$ and a list of rectangles $U_i\times Y_i$ whose union has
indicator matrix $P$. Every output satisfies
\begin{equation}\label{eq:ord}
            F\le AB,\qquad AB\le F\vee P\le\ordp(A,B).
\end{equation}
There are $\Ot(n/k)$ rectangles in total. We store one group
explicitly, with $\sum_i|U_i|=\Ot(nk)$ over this group. The other
group has $\Ot(n/T)$ rectangles. We store the indicator vectors of
their row and column sets as the columns and rows, respectively, of
two Boolean matrices whose product represents their union. The running
time, both in expectation and with high probability, is
\begin{equation}\label{eq:booltime}
       \Ot\!\left(n^2k+nT^2+n^{\omega(1,1-2\lambda,1)+o(1)}\right).
\end{equation}
\end{lemma}

\begin{proof}
We start with the bipartite graph of $A$, a zero matrix $F$ and an
empty list of rectangles. We delete edges of this graph but leave $B$
unchanged. Write $N(z)$ for the current row neighbors of $z$ and
$\deg(z)=|N(z)|$. An entry is \emph{covered} if it belongs to a
rectangle on the list or has been set to one in $F$.

Deleting an edge $ux$ can destroy a direct witness only for entries
in $\{u\}\times N_B(x)$. Our invariant is that all these entries
are covered before we delete $ux$. Witnesses for
entries already covered remain valid in the original graph.

We first reduce the row degrees to make counting common neighbors
inexpensive. We then remove large overlaps between columns and
sample among the surviving columns. The overlap bound will let us
limit the final enumeration to $\Ot(n^2k)$ direct witnesses.

\paragraph{Reducing the row degrees.}
We want fewer than $T$ neighbors per row. If $z$ is among the first
$T$ neighbors of a row $u$, then the walk $u,z,u,x$ reaches every
later neighbor $x$ of $u$ in the required order. We choose a small
set of such columns so that we can process the rows together.

For each row with at least $T$ neighbors, take its first $T$ neighbors
in the given order. The greedy hitting set algorithm selects $\Ot(n/T)$
columns so that each such row has a selected column among its first
$T$ neighbors. Assign each such row to one of these columns and let
$U_z$ be the set of rows assigned to $z$.

All rows in $U_z$ share the neighbor $z$. If some $u'\in U_z$ is
adjacent to a column $x\succeq z$, then every $u\in U_z$ can reach
$x$ by the walk $u,z,u',x$. Row $z$ of $H_1$ records all such columns.
\[
           H_1(z,x)=[z\preceq x]\ \wedge\ \bigvee_{u'\in U_z}A_{u'x}.
\]
Multiplying $H_1$ by $B$ extends these walks by one edge. For each
selected $z$, we add the rectangle $U_z\times\{y:(H_1B)_{zy}=1\}$.
This is \eqref{eq:rectangle} restricted to $U_z$,
with $J=\{x:H_1(z,x)=1\}$. In particular, taking $u'=u$ shows that
for each $u\in U_z$ we can delete every edge $ux$ with $x\succeq z$.
Only neighbors preceding $z$ can remain, and there are fewer than $T$.

The remaining graph thus has at most $nT$ edges. Constructing the groups
and $H_1$ takes $\Ot(n^2)$ time since each row belongs to at most one
group. The product $H_1 B$ has dimensions $(\Ot(n/T),n,n)$.

\paragraph{Grouping columns by degree.}
For a fixed $y$, a column $z$ with $B_{zy}=1$ contributes $\deg(z)$
direct witnesses. To make these contributions comparable, we process
degrees in decreasing powers of two. Start with the smallest power
of two $D\ge n$. While $D>k$, process the interval $(\ell,D]$ with
$\ell=\max(k,D/2)$, then halve $D$. At the start of each iteration
all remaining columns have degree at most $D$.
Call a column \emph{active} if its current degree exceeds $\ell$.
We first remove large overlaps, setting aside any column whose degree
drops to at most $\ell$. We then use sampling and direct enumeration
to cover $N(z)\times N_B(z)$ for every column $z$ that remains active.
We delete all edges incident to these columns, leaving a maximum column
degree of at most $\ell$.

\paragraph{Removing large overlaps in one pass.}
For active columns $z,x$, let their \emph{codegree} be
$c(z,x)=|N(z)\cap N(x)|$. If $z$ shares many neighbors with several
columns $x\succeq z$, a single rectangle can cover the contributions
of many edges. We exploit this observation to ensure that
$\sum_{x\in J}c(z,x)\le Dk$ for every remaining active column $z$
and every set $J$ of at most $T$ remaining active columns $x\succeq z$.
Since $T=k^2$, terms of size at most $D/(2k)$ can account for at
most half of this bound. We need only sum the larger terms.

Visit the columns once in any order, skipping those that are no
longer active. At $z$, form the set $J_z$ and test the inequality
\begin{equation}\label{eq:sweep}
 J_z=\{x\text{ active}:z\preceq x,\ c(z,x)>D/(2k)\},
 \qquad \sum_{x\in J_z}c(z,x)>Dk/2 .
\end{equation}
If the test succeeds, add the rectangle
\eqref{eq:rectangle} with $J=J_z$ and delete all edges between
$N(z)$ and $J_z$. Use the sets from just before the deletion.
For every deleted edge $ux$, the rectangle contains
$\{u\}\times N_B(x)$, preserving the invariant. After deleting the
whole batch, set aside all columns whose degrees have fallen to at
most $\ell$. Their remaining edges are processed in a later interval
or in the final enumeration.

To see why one pass suffices, fix a column $z$ still active after
the pass. It was active when visited. Since $c(z,z)=\deg(z)>D/2$,
we had $z\in J_z$, so a successful test would have deleted every
edge at $z$. The test must therefore have failed. No column becomes
active during the pass and no codegree increases. Thus the sum over
the final $J_z$ is still at most $Dk/2$. For any set $J$ of at most
$T$ surviving active columns $x\succeq z$, the terms outside $J_z$
are each at most $D/(2k)$. It follows that
\begin{equation}\label{eq:cd}
       \sum_{x\in J}c(z,x)
       \le \frac{Dk}{2}+|J|\frac{D}{2k}\le Dk .
\end{equation}

\emph{Constructing the rectangles.}
Let $h$ be the number of rectangles added in this pass. By \eqref{eq:sweep},
each deletes more than $Dk/2$ edges, and no edge is deleted twice.
Counting edges by columns gives $hDk/2\le nD$, so $h\le 2n/k$.
Counting by rows gives $hDk/2\le nT$, so $hD\le 2nT/k=2nk$.
Each rectangle has at most $D$ rows and $n$ columns. Thus the row sets
have total size at most $hD$, and writing the rectangles into $P$
takes $O(hDn)=O(n^2k)$ time.

To form $\bigcup_{x\in J_z}N_B(x)$, we scan row $x$ of $B$ for each
$x\in J_z$. Each time we do so, column $x$ of $A$ loses more than
$D/(2k)$ of its at most $D$ edges. Thus we scan each row of $B$
fewer than $2k$ times per interval, again spending $O(n^2k)$ time.

\emph{Testing for overlaps.}
Build adjacency lists for the active edges at the start of the pass.
At $z$, scan the list of each $u\in N(z)$, skipping deleted edges and
inactive columns. Counting occurrences of $x$ gives $c(z,x)$.
If \eqref{eq:sweep} holds, mark $J_z$ and scan again to identify the
edges to delete. A row list of length $d_u<T$ is scanned only when
we visit one of its $d_u$ columns, at most twice per visit. Thus row
$u$ costs $O(d_u^2)$ time. Including $O(n)$ per column to initialize
and inspect the counters, the tests take $O(n^2+\sum_u d_u^2)=O(n^2+nT^2)$
time per interval.

\paragraph{Sampling the remaining columns.}
Fix an active column $z$ and an output column $y$. Any column in
\[
          J_{zy}=\{x\text{ active}:z\preceq x,\ c(z,x)>0,\ B_{xy}=1\}
\]
can certify \emph{all} entries in $N(z)\times\{y\}$. We sample to hit
the large sets $J_{zy}$. For the small sets, \eqref{eq:cd} will bound
the work left for direct enumeration.

If no column remains active, proceed to the next interval. Otherwise,
in each trial we draw $\lceil 3n\ln n/T\rceil$ columns uniformly at
random with replacement from the remaining active columns. Let $S'$
be the set of distinct columns drawn.

From each $x\in S'$, we trace the detour backwards along
$x\to u'\to z\to u$ with $z\preceq x$. We record the columns reached
after two steps in $H_2$ and the rows reached after three steps in $H_3$.

First mark the rows $u'\in N(x)$. One scan of the active edges finds
all columns $z\preceq x$ adjacent to a marked row. A second scan finds
all rows $u$ adjacent to any such $z$. For column $x$ we thus obtain
\[
  H_2(z,x)=[z\preceq x\ \text{and}\ c(z,x)>0],
  \qquad
  H_3(u,x)=\bigvee_{z:\,u\in N(z)} H_2(z,x),
\]
where $z$ ranges over active columns. Each row has fewer than $T$
neighbors, so the scans cost $O(nT)$ per sampled column. Since
$|S'|=\Ot(n/T)$, the total time per trial for $H_2$ and $H_3$ is
$\Ot((n/T)\cdot nT)=\Ot(n^2)$.

Compute $Q=H_2 B[S',Y]$, where $B[S',Y]$ consists of the rows of $B$
indexed by $S'$.
Then $Q_{zy}=1$ exactly when $S'$ hits $J_{zy}$. Each sampled $x$
defines a rectangle $\{u:H_3(u,x)=1\}\times N_B(x)$, a union of
rectangles of the form \eqref{eq:rectangle} with $J=\{x\}$.

\paragraph{Bounding the work left for direct enumeration.}
The sample need not cover every entry. What matters is whether we
can afford to enumerate the remaining witnesses. For each $y$, let
\[
     X_y=\{z\text{ active}:B_{zy}=1,\ Q_{zy}=0\},
     \qquad I_y=\sum_{z\in X_y}\deg(z).
\]
Here $I_y$ counts the walks $u,z,y$ with $z\in X_y$. Summing degrees
gives all $I_y$ in $O(n^2)$ time without enumerating these walks.
We accept the sample if
\begin{equation}\label{eq:gate}
                          \sum_y I_y\le4n^2k .
\end{equation}
Otherwise we resample independently, leaving the active graph and the
outputs unchanged.

For an accepted sample, fix an active $z$ and $y\in Y$ with
$B_{zy}=1$. We must cover $N(z)\times\{y\}$.

\emph{Case $Q_{zy}=1$.} Some $x\in S'$ satisfies $H_2(z,x)=B_{xy}=1$.
Then $H_3(u,x)=1$ for every $u\in N(z)$, so the rectangle for $x$
covers $N(z)\times\{y\}$. We save $H_3$ and $B[S',Y]$ once per
interval to represent all these rectangles in $P$.

\emph{Case $Q_{zy}=0$.} Then $z\in X_y$. We scan $N(z)$ and set
$F_{uy}=1$ for each $u\in N(z)$. Over all such pairs $(z,y)$,
these scans take $O(\sum_y I_y)$ time.

Thus every active edge $uz$ can be deleted, since all entries in
$\{u\}\times N_B(z)$ are covered.

After the last interval every remaining column has degree at most $k$.
We enumerate its direct witnesses in $O(n^2k)$ time in total and set
the corresponding entries of $F$ to one. Thus each direct witness
was either enumerated or covered before its edge was deleted.
This proves $AB\le F\vee P$. Only direct witnesses contribute to $F$,
and every rectangle has detour witnesses, giving the other inequalities
in \eqref{eq:ord}.

\paragraph{Probability of acceptance.}
Condition on all choices made before a trial. For $|J_{zy}|\ge T$,
each draw hits $J_{zy}$ with probability at least $T/n$, so $S'$
misses it with probability at most $(1-T/n)^{\lceil 3n\ln n/T\rceil}
\le n^{-3}$. A union bound over at most $n^2$ pairs shows that $S'$
hits all such sets with probability at least $1-1/n\ge 1/2$.

Suppose all these sets are hit. For $z\in X_y$, we have $Q_{zy}=0$
and hence $|J_{zy}|<T$. Every $x\in X_y$ with $z\preceq x$ and
$c(z,x)>0$ lies in $J_{zy}$, so \eqref{eq:cd} bounds the sum of these
codegrees by $Dk$. To see why this limits $I_y$, let $f(u)$ count the
neighbors of $u$ in $X_y$. Many walks ending at $y$ would force many
pairs of columns in $X_y$ to share a row. Indeed, $\sum_u f(u)=I_y$,
so Cauchy--Schwarz and symmetry give
\begin{align*}
 \frac{I_y^2}{n}
  &\le\sum_u f(u)^2=\sum_{z,x\in X_y} c(z,x)
   \le 2\sum_{z\in X_y}\sum_{\substack{x\in X_y\\z\preceq x}}c(z,x)\\
  &\le 2|X_y|Dk\le 4k I_y .
\end{align*}
The last line uses \eqref{eq:cd} and the fact that each active column
has degree greater than $D/2$. Hence $I_y\le4nk$ for every $y$, which
implies \eqref{eq:gate}. The conditional probability of acceptance is
therefore at least $1/2$. The expected number of trials per interval is
at most two, and the probability of needing more than $j$ trials is at
most $2^{-j}$. By a union bound, every interval requires $O(\log n)$
trials with high probability.

\paragraph{Output size and running time.}
The $\Ot(n/T)$ rectangles for high-degree rows have disjoint row sets.
In each of $O(\log n)$ intervals, the overlap tests add at most $2n/k$
rectangles whose row sets have total size at most $2nk$. Thus we store
$\Ot(n/k)$ rectangles explicitly, with $\sum_i|U_i|=\Ot(nk)$.

For each of the $\Ot(n/T)$ rectangles from accepted samples, append the
corresponding column of $H_3$ to $H$ and row of $B[S',Y]$ to $J$.
Then $HJ$ gives their union, so we set $P\gets P\vee HJ$.

Writing the explicit rectangles and enumerating direct witnesses take $\Ot(n^2k)$
time, and the overlap tests take $\Ot(n^2+nT^2)$ time. Up to permutation,
$H_1B$, $Q$ and $HJ$ have dimensions at most $(n,\Ot(n/T),n)$.
Since $n/T\le n^{1-2\lambda}$, the bounds on the number of trials
give \eqref{eq:booltime}.
\end{proof}

\subsection{A detour on at most one side}\label{sec:mixed}

It suffices to cover $PC^\T$ and $FC^\T$. In $PC^\T$, allowing
another detour could replace \emph{both} the prefix and the suffix
by three steps each. We compute this product exactly by extending
each rectangle of $P$ with a single edge of $C$. For $FC^\T$ we
can still allow a detour in $C$, so we apply \cref{lem:ordered}
to the transposed product (\cref{fig:walks}).

\begin{lemma}\label[lemma]{lem:mixed}
Fix $\lambda,k,T$ as in \cref{lem:ordered}, and let $m_C$ be the
number of nonzero entries of $C$. A randomized algorithm computes
Boolean matrices $M_L,M_R$ indexed by $U\times V$ that always satisfy
\begin{align}
       ABC^\T &\le M_L\vee M_R,\label{eq:cover}\\
       M_L &\le \ordp(A,B)C^\T,
          & M_R &\le ABC^\T CC^\T .\label{eq:allowed}
\end{align}
The running time in expectation and with high probability is the bound
in \eqref{eq:booltime} plus $\Ot((n/k)(m_C+n))$.
\end{lemma}
\begin{proof}
Apply \cref{lem:ordered} to $(A,B)$ and set $M_L=PC^\T$.
Since $P\le\ordp(A,B)$, this gives the first bound in \eqref{eq:allowed}.
Multiplication by $C^\T$ replaces the column set $Y_i$ of each rectangle
$U_i\times Y_i$ by $\{v:\exists y\in Y_i,\ C_{vy}=1\}$.
We can compute this set in $O(m_C+n)$ time by scanning the nonzero
entries of $C$ and testing membership in $Y_i$ using an indicator
vector. For the rectangles stored explicitly, the bound on
$\sum_i|U_i|$ gives a total of $\Ot(n^2k)$ time to write the resulting
entries. For the sampled rectangles, let $H$ and $J$ be the two
indicator matrices returned by \cref{lem:ordered}. Their contribution
is $(HJ)C^\T=H(JC^\T)$. The same scans give $JC^\T$, one row per
rectangle. The remaining product has inner dimension $\Ot(n/T)$,
so it fits within \eqref{eq:booltime}.

It remains to cover $FC^\T$. With fresh randomness, apply
\cref{lem:ordered} to $(C,F^\T)$ using any order on $Y$. Denote the
outputs by $F',P'$ and let $M_R=(F'\vee P')^\T$. Dropping the order
constraint can only add walks, so
$\ordp(C,F^\T)\le CC^\T CF^\T$. Transposing gives
\[
       FC^\T\le M_R\le FC^\T CC^\T\le ABC^\T CC^\T.
\]
Thus $ABC^\T\le PC^\T\vee FC^\T\le M_L\vee M_R$. The time bound for
the second call holds conditional on every output of the first call.
\end{proof}

\section{The randomized algorithm}\label{sec:rand}

Let $q=\lceil n^b\rceil$ for fixed $0<b<1/2$. On a graph $K$ with
$O(nq)$ edges, computing $\Done$ as in \cref{sec:det} takes $\Ot(n^2q)$
time. Restricting the searches to $\Ot(n/q)$ pivot rows takes $\Ot(n^2)$ time.

For two missing edges, we can still join two walks at a pivot.
The difficulty is a shortest path with just one missing edge $xy$.
If the prefix to $x$ or the suffix from $y$ is long enough, we can
afford a detour through a pivot (\cref{sec:missing}). Otherwise we
know both lengths exactly. We join the two subpaths using
\cref{lem:mixed} and bound the stretch with the help of two further
estimates via pivots (\cref{sec:local,sec:block,sec:margin}).

The parameter $q$ controls the number of nearest vertices we store
per source. For fixed $0<\lambda<1/2$ and $0<s<1$, we use
$k=\lceil n^\lambda\rceil$ and $T=k^2$ in \cref{lem:mixed} and
$O(n^s)$ target blocks in \cref{sec:block}. We use $g$ from
\cref{lem:grid} with $h=7$, so $\eta=1/128$.

We compute all candidates in both orientations. Only for the analysis
do we fix a shortest $u$--$v$ path $\pi$ of length $d=d(u,v)$.

\subsection{Local distances and distances from pivots}\label{sec:rows}

We choose the pivots so that fewer than $q$ vertices are closer to
each $u$ than its pivot. This bounds both the number of edges in $K$
and the number of prefix and suffix distances we need to store.

\paragraph{Finding the nearest vertices.}
For each $u$, let $\Gamma(u,q)$ consist of $q$ nearest vertices to $u$
in $G$, including $u$, with ties broken arbitrarily. To find these
vertices and their distances, temporarily replace each edge by two
opposite arcs and keep only the $q$ lightest outgoing arcs at each
vertex (all if fewer). Run Dijkstra's algorithm from each $u$ until
it settles $q$ vertices. Each search scans at most $q^2$ arcs, for a
total of $\Ot(n^2+nq^2)$ time including sorting and initialization.

\paragraph{Pivots and the auxiliary graph.}
We use the greedy hitting set algorithm to find a set $S\subseteq V$
of size $\Ot(n/q)$ meeting every $\Gamma(u,q)$. For each $u\in V$,
its \emph{pivot} $p(u)$ is a closest vertex of $S$ in $G$, breaking
ties by a fixed vertex order, and its \emph{radius} is
$R_u=d(u,p(u))=d(u,S)$. We compute all pivots and radii by a single
run of Dijkstra's algorithm from $S$ on the full undirected graph $G$.

We retain an edge if its weight is strictly less than the radius of
at least one endpoint. Thus we keep the original weights on
\[
             E_S=\{xy\in E:w(xy)<\max\{R_x,R_y\}\}
\]
and call an edge $xy\in E$ \emph{missing} if $w(xy)\ge\max\{R_x,R_y\}$.
The auxiliary graph $K$ consists of $(V,E_S)$ and an undirected
shortcut $up(u)$ of weight $R_u$ for each $u\notin S$. For $u\in S$
the shortcut is the empty path. Each shortcut represents a path in
$G$ of the same length, so the distance matrix $\DK$ of $K$ satisfies
$\DK(u,v)\ge d(u,v)$.

Since $S$ meets $\Gamma(u,q)$, $R_u$ is at most the distance to the
$q$th nearest vertex. Hence the open ball
$\operatorname{ball}(u,S)=\{x\in V:d(u,x)<R_u\}$ lies in $\Gamma(u,q)$
and has fewer than $q$ vertices, even if there are ties. Each edge
$ux$ with $w(ux)<R_u$ has $x$ in this ball. Summing over $u$ and
including the shortcuts gives $|E(K)|=O(nq)$.

\paragraph{Local pairs.}
We call $(u,x)$ a \emph{local pair} if $u=x$,
$x\in\operatorname{ball}(u,S)$ or $u\in\operatorname{ball}(x,S)$.
We include the diagonal explicitly since a pivot has an empty open
ball. The corresponding symmetric matrix is
\begin{equation}\label{eq:local}
       \Dloc(u,x)=
       \begin{cases}
          d(u,x), & u=x\ \text{or}\ d(u,x)<\max(R_u,R_x),\\
          +\infty,&\text{otherwise}.
       \end{cases}
\end{equation}
To construct $\Dloc$, keep the distances strictly below $R_u$ in
each list $\Gamma(u,q)$, add the reverse pairs and set the diagonal
to zero. This gives $O(nq)$ finite entries. Each equals $\DK(u,x)$
since a shortest path from a vertex to any vertex in its open ball
uses only edges of $E_S$ (\cref{sec:preprocess}).

\begin{figure}[ht]
\centering
\begin{tikzpicture}[x=1cm,y=1.14cm,font=\small,semithick]
  \foreach \level/\row in {2/{\Pdir},1/{P_1,\,P'_1},0/{P_2}}{
    \node[anchor=east] at (-.68,\level) {$\row$};
    \foreach \a/\lab in {0/p,2/x,3.6/y,9/u}
       \fill (\a,\level) circle (1.5pt) node[below=1pt] {$\lab$};
    \draw[dashed] (2,\level)--node[above] {$G$} (3.6,\level);
  }
  \draw (0,2)--node[above] {$R_x$} (2,2);
  \foreach \level in {0,1}
     \draw (0,\level)--node[above] {$K$} (2,\level);
  \foreach \level in {1,2}
     \draw (3.6,\level)--node[above] {$K$} (9,\level);
  \draw (3.6,0)--node[above] {$K$} (5.4,0);
  \draw[dashed] (5.4,0)--node[above] {$G$} (7,0);
  \draw (7,0)--node[above] {$K$} (9,0);
  \foreach \a/\lab in {5.4/{x'},7/{y'}}
      \fill (\a,0) circle (1.5pt) node[below=1pt] {$\lab$};
\end{tikzpicture}
\caption{Walks from a pivot $p$ to $u$. Solid segments are paths in
$K$. In the first row, $p=p(x)$ and the first segment is the shortcut
to $x$. Each dashed segment allows one edge of $G$ or an empty step.
The middle row has two estimates because we use two different offsets.}
\label{fig:pivotrows}
\end{figure}
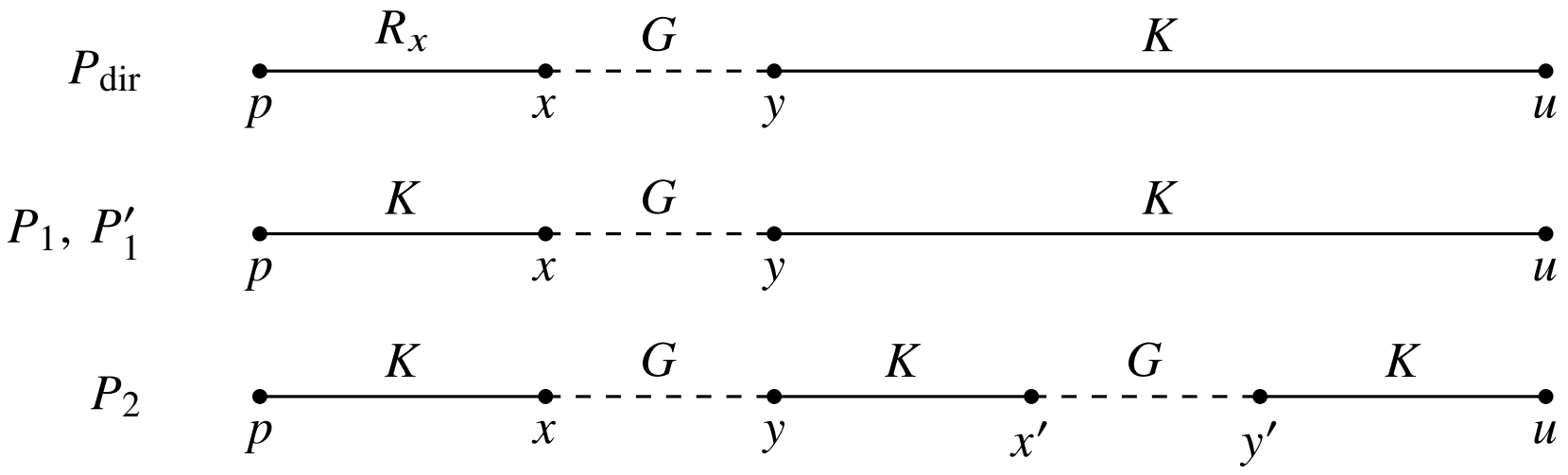

\paragraph{Computations from pivots.}
We store five matrices with rows indexed by $S$ and columns by $V$.
$P_0$ gives exact distances in $K$. The other four matrices allow
one or two additional edges of $G$, as shown in \cref{fig:pivotrows}.
The key distinction is where we can take the first such edge $xy$.
If we take it immediately after the shortcut from $p(x)$ to $x$,
then $x$ determines the source pivot. A single scan of $W$ thus
initializes all searches for $\Pdir$. For an arbitrary path in $K$ before
$xy$, we use rounded products instead.

The two exact matrices are
\begin{equation}\label{eq:rows}
  P_0(p,u)=\DK(p,u),\qquad
  \Pdir(p,u)=\min_{\substack{x:\,p(x)=p\\y\in V}}
       \{R_x+W(x,y)+\DK(y,u)\}.
\end{equation}
For $P_0$, run Dijkstra's algorithm on $K$ from each $p\in S$.
For $\Pdir$, initialize all labels to $+\infty$. Each finite entry
$W(x,y)$ contributes $R_x+W(x,y)$ to the initial label of $y$ for
source $p(x)$. Keep the minimum for each label and run Dijkstra's
algorithm on $K$ once per pivot with these labels.
The scan takes $O(n^2)$ time, and the two sets of $|S|$ searches
take $\Ot(|S|(n+|E(K)|))=\Ot(n^2)$ time in total.

\paragraph{Extending and combining walks.}
We use two rounded products. $\crossop_j$ extends a walk from $p$
to $x$ by one edge $xy$ of $G$, allowing $x=y$ at cost zero.
We then apply $\Phi_K$ to append a path in $K$. The second product
$\joinop_{i,j}$ joins two walks at a common pivot, reversing the first.

The indices specify the offsets. Suppose a walk reaches $x$ at cost
$jt$ and $R_x=R_y=w(xy)=t$. We can avoid rounding error by subtracting
$jR_x$ from the first length and adding $jR_x-(j+1)R_y$ to the edge
weight. Both terms vanish, and we restore $(j+1)R_y$ at the end.
Similarly, a join shifts the two lengths by $-iR_u$ and $-jR_v$.
For $S\times V$ matrices $F,F'$ and nonnegative integers $i,j$, define
\begin{align}
 \crossop_j(F)(p,y)
   &=(j+1)R_y+\min_x\{g(F(p,x)-jR_x)+g(W(x,y)+jR_x-(j+1)R_y)\},
      \label{eq:cross}\\
 \joinop_{i,j}(F,F')(u,v)
   &=iR_u+jR_v+\min_{p\in S}\{g(F(p,u)-iR_u)+g(F'(p,v)-jR_v)\}.
      \label{eq:join}
\end{align}
Without rounding, the offsets cancel for each choice of $x$ or $p$.
Since $g$ rounds up, both operations preserve upper bounds on distances.
We apply \cref{cor:rounded} with $|S|$ rows for $\crossop_j$ and
inner dimension $|S|$ for $\joinop_{i,j}$.

For the first additional edge, the tight cases differ. The walk to
$x$ may use just a shortcut of length $t$ (\cref{sec:multicase}) or
also a prefix of length $t$ (\cref{sec:missing}). Hence we use $j=1$
for $P_1$ and $j=2$ for $P'_1$. Extending $P_1$ again gives $P_2$.
\begin{equation}\label{eq:xy}
        P_1=\Phi_K(\crossop_1(P_0)),\qquad
        P'_1=\Phi_K(\crossop_2(P_0)),\qquad P_2=\Phi_K(\crossop_2(P_1)).
\end{equation}

\subsection{Paths with no missing edges or at least two missing edges}\label{sec:multicase}

\paragraph{No missing edges.}
A shortest path can lie entirely in $K$ and still be far from every
pivot. The sparsity of $K$ lets us approximate its distances directly
in near-quadratic time.
We run the deterministic $2$-APASP algorithm of
\papercite[Theorem~5]{KRQV}{Kirkpatrick et al.}
on each connected component of $K$ and set estimates between components
to $+\infty$. This takes $\Ot(n^2+|E(K)|\sqrt n)=\Ot(n^2)$ time.
The resulting estimates are at least $\DK(u,v)\ge d(u,v)$. If a shortest
$u$--$v$ path has no missing edge, then $\DK(u,v)=d$, and the estimate
is at most $2d$.

\paragraph{Three or more missing edges.}
We compute $\Dvia$ as in \eqref{eq:far}, using
\papercite[Theorem~5]{EN}{Elkin and Neiman} with $\kappa=10$ and
approximation parameter $1/20$ on $G$. We round the estimates from
$S$ down to integers before forming the rounded product.
Among any three missing edges on $\pi$, one has weight at most $d/3$,
so $\Dvia(u,v)\le 2d$ by \cref{lem:light}.

\paragraph{Two missing edges.}
Let $xy$ and $y'z$ be the two missing edges of $\pi$ in order, with
weights $w_1,w_2$. Write $A_0,B,C_0$ for the lengths of the retained
subpaths $\pi[u,x]$, $\pi[y,y']$, $\pi[z,v]$ (\cref{fig:paths}(a)).
As in \cref{sec:det}, we detour through the pivot of an endpoint of
minimum radius $t=\min\{R_x,R_y,R_{y'},R_z\}$. This leaves
\[
          \Delta=d-2t=A_0+B+C_0+(w_1-t)+(w_2-t)
\]
for rounding. Each summand is nonnegative since both edges are missing.

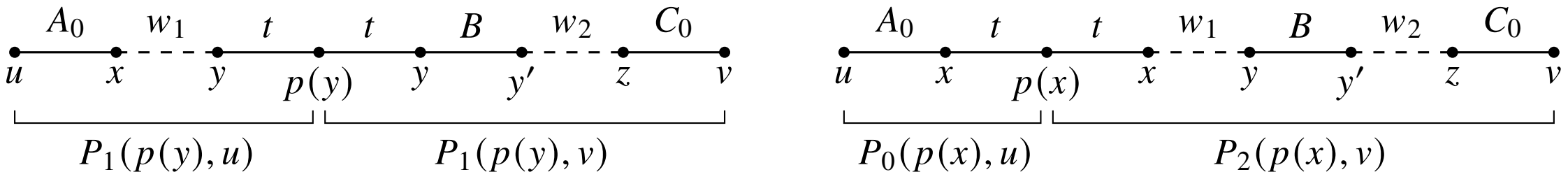
\begin{figure}[ht]
\centering
\begin{tikzpicture}[x=.96cm,y=1cm,font=\small,semithick]
  \foreach \shift/\split in {0/3,7.85/2}{
    \begin{scope}[xshift=\shift cm]
      \draw (0,0)--node[above]{$A_0$}(1,0);
      \draw (4,0)--node[above]{$B$}(5,0);
      \draw[dashed] (5,0)--node[above]{$w_2$}(6,0);
      \draw (6,0)--node[above]{$C_0$}(7,0);
      \draw (\split-1,0)--node[above]{$t$}(\split,0)
                         --node[above]{$t$}(\split+1,0);
      \foreach \i in {0,...,7} \fill (\i,0) circle (1.5pt);
      \draw[thin] (0,-.55) -- (0,-.67) -| (\split-.06,-.55);
      \draw[thin] (\split+.06,-.55) |- (7,-.67) -- (7,-.55);
    \end{scope}
  }
  \draw[dashed] (1,0)--node[above]{$w_1$}(2,0);
  \foreach \i/\name in {0/u,1/x,2/y,3/{p(y)},4/y,5/{y'},6/z,7/v}
    \node[below] at (\i,0) {$\name$};
  \node[below] at (1.5,-.67) {$P_1(p(y),u)$};
  \node[below] at (5,-.67) {$P_1(p(y),v)$};
  \begin{scope}[xshift=7.85cm]
    \draw[dashed] (3,0)--node[above]{$w_1$}(4,0);
    \foreach \i/\name in {0/u,1/x,2/{p(x)},3/x,4/y,5/{y'},6/z,7/v}
      \node[below] at (\i,0) {$\name$};
    \node[below] at (1,-.67) {$P_0(p(x),u)$};
    \node[below] at (4.5,-.67) {$P_2(p(x),v)$};
  \end{scope}
\end{tikzpicture}
\caption{The two walks for $\Pin$ (left) and $\Pout$ (right).
Read each diagram from the pivot toward $u$ and $v$. When $\Delta=0$,
each walk contributes $t$ for the shortcut and $t$ for each missing
edge (dashed) it crosses.}
\label{fig:twojoins}
\end{figure}

From the pivot, take the shortcut of length $t$ to the chosen endpoint
and follow $\pi$ in both directions (\cref{fig:twojoins}).
At an inner endpoint ($y$ or $y'$),
each walk crosses one missing edge. At an outer endpoint (say $x$),
the walk to $u$ crosses none and the walk to $v$ crosses both.
When $\Delta=0$, the two lengths are therefore $2t,2t$ in the first
case and $t,3t$ in the second. This determines the offsets in
\begin{equation}\label{eq:twojoins}
             \Pin=\joinop_{2,2}(P_1,P_1),\qquad \Pout=\joinop_{1,3}(P_0,P_2).
\end{equation}
Both products minimize over all pivots.

\begin{lemma}\label[lemma]{lem:twoRand}
If a shortest $u$--$v$ path has exactly two missing edges, the
minimum of $\Pin,\Pout,\Pout^\T$ at $(u,v)$ is at most $2d$.
\end{lemma}
\begin{proof}
Fix the pivot $p$ chosen above. Consider a prefix of either walk
that includes the shortcut and crosses $h$ missing edges. Its length
lies in $[(h+1)t,(h+1)t+\Delta]$. Indeed, after accounting for the
shortcut and $t$ per missing edge, the remaining length is a sum
of retained lengths and excess weights $w_i-t$ totaling at most $\Delta$.
We only need an upper bound on how much an estimate can exceed
the length of the chosen walk.

\emph{Extending a walk.}
Just before the $j$th missing edge $rr'$ of weight $w$, the walk
has length $\ell\in[jt,jt+\Delta]$, where $j=1$ or $2$. Suppose
our estimate at $r$ is at most $\ell+e$, initially with $e=0$
since $P_0$ is exact in $K$. In $\crossop_j$ the two arguments
of $g$ for this edge are bounded above by
\[
   (\ell-jt)+e-j(R_r-t),\qquad
   (w-t)+j(R_r-t)-(j+1)(R_{r'}-t).
\]
Since $t\le R_r,R_{r'}\le w\le t+\Delta$, these upper bounds
have magnitudes at most $j\Delta+e$ and $(j+1)\Delta$.
By \cref{obs:offsets}, the new error is at most
$(1+\eta)e+(2j+1)\eta\Delta$. Appending a retained subpath by
$\Phi_K$ adds no error. Thus the errors for $P_0,P_1,P_2$ are
at most $0,3\eta\Delta,9\eta\Delta$, respectively.

\emph{Joining the walks.}
Take $(i,j)=(2,2)$ at an inner endpoint and $(1,3)$ at an outer
endpoint, reversing $\pi$ if necessary. The two lengths
$\ell_u,\ell_v$ sum to $d+2t$ and satisfy
\[
     0\le\ell_u-it\le\Delta,\qquad 0\le\ell_v-jt\le\Delta .
\]
Write $e_u,e_v$ for the error bounds just obtained. Their sum
$e=e_u+e_v$ is at most $9\eta\Delta$ in either case. By \eqref{eq:lip},
$|R_u-t|\le A_0+w_1-t\le\Delta$ and similarly $|R_v-t|\le\Delta$.
Thus the upper bounds on the two arguments of $g$ in $\joinop_{i,j}$
satisfy
\[
 |\ell_u+e_u-iR_u|+|\ell_v+e_v-jR_v|
 \le (i+j+2)\Delta+e=6\Delta+e.
\]
Applying \cref{obs:offsets} once more gives an estimate of at most
$d+2t+e+\eta(6\Delta+e)\le d+2t+16\eta\Delta\le2d$.
\end{proof}

\subsection{One missing edge and a nonlocal pair}\label{sec:missing}

Suppose $xy$ is the only missing edge of $\pi$. Write
$a=d(u,x)$, $w=w(xy)$ and $c=d(y,v)$, so $d=a+w+c$
(\cref{fig:paths}(b)). If $(u,x)$ is nonlocal, then
$a\ge\max\{R_u,R_x\}$ by \eqref{eq:local}. Thus the prefix plays
the role of a second missing edge in the error analysis, even though
we can traverse it entirely in $K$.

We detour through the pivot of a vertex attaining
$t=\min\{R_u,R_x,R_y\}$ (\cref{fig:nonlocal}). From $p(x)$ or $p(y)$
we can cross the
missing edge immediately after the shortcut, so $\Pdir$ suffices.
From $p(u)$ we must first follow the prefix to $x$. When $d=2t$,
the shortcut and prefix each have length $t$, which explains the
offset $2R_x$ in $P'_1$. We compute all three estimates in
\cref{tab:missing} for every ordered pair.

\begin{figure}[ht]
\centering
\begin{minipage}[c]{.365\linewidth}
\centering
\begin{tikzpicture}[x=1.61cm,y=1cm,font=\small,semithick]
  \draw (0,0)--node[above]{$a$}(1,0);
  \draw[dashed] (1,0)--node[above]{$w$}(2,0);
  \draw (2,0)--node[above]{$c$}(3,0);
  \foreach \i/\name in {0/u,1/x,2/y}{
    \draw (\i,0)--node[left]{$R_{\name}$}(\i,1);
    \fill (\i,1) circle (1.5pt) node[above] {$p(\name)$};
  }
  \foreach \i/\name in {0/u,1/x,2/y,3/v}
    \fill (\i,0) circle (1.5pt) node[below] {$\name$};
\end{tikzpicture}
\caption{Each detour uses one shortcut twice and crosses $xy$ once.}
\label{fig:nonlocal}
\end{minipage}\hfill
\begin{minipage}[c]{.605\linewidth}
\centering\small
\captionsetup{type=table}
\caption{Walk lengths from each pivot when its shortcut has length
$t$. The algorithm uses only the last column.}
\label{tab:missing}
\setlength{\tabcolsep}{3pt}
\begin{tabular*}{\linewidth}{@{\extracolsep{\fill}}llll@{}}
\toprule
Pivot & To $u$ & To $v$ & Estimate at $(u,v)$\\
\midrule
$p(y)$ & $t+w+a$ & $t+c$ & $\joinop_{3,1}(\Pdir,P_0)(u,v)$\\
$p(x)$ & $t+a$ & $t+w+c$ & $\joinop_{2,2}(P_0,\Pdir)(u,v)$\\
$p(u)$ & $t$ & $t+a+w+c$ & $R_u+P'_1(p(u),v)$\\
\bottomrule
\end{tabular*}
\end{minipage}
\end{figure}

\begin{lemma}\label[lemma]{lem:nonlocal}
Suppose a shortest $u$--$v$ path has a unique missing edge $xy$.
If $(u,x)$ or $(v,y)$ is nonlocal, then one of the estimates in
\cref{tab:missing}, in one of the two orientations, is at most $2d$.
\end{lemma}
\begin{proof}
Orient $\pi$ so that $(u,x)$ is nonlocal. The remaining allowance is
$\Delta=d-2t=(a-t)+(w-t)+c$. Since $a\ge\max\{R_u,R_x\}$ and
$w\ge\max\{R_x,R_y\}$, all three summands are nonnegative.
In particular, $R_u,R_x,R_y\in[t,t+\Delta]$, and
$|R_v-t|\le c+R_y-t\le\Delta$.

If $R_y=t$ or $R_x=t$, the two lengths in the corresponding row
bound the entries of $\Pdir$ and $P_0$ used in the join. For the
indices $i,j$ in that row, these lengths are in $[it,it+\Delta]$
and $[jt,jt+\Delta]$, respectively. Thus the joining argument in
\cref{lem:twoRand} applies with zero prior error and gives at most
$d+2t+6\eta\Delta$.

If $R_u=t$, the shortcut and prefix give $P_0(p(u),x)\le t+a$.
The walk length $\ell=t+a$ lies in $[2t,2t+\Delta]$, and
$t\le R_x,R_y\le w\le t+\Delta$. Thus the extension argument in
\cref{lem:twoRand} applies with $j=2$ and $e=0$, even though $xy$
is the only missing edge. The rounding error in $\crossop_2(P_0)$
is at most $5\eta\Delta$. Appending the suffix
and adding $R_u$ gives $R_u+P'_1(p(u),v)\le d+2t+5\eta\Delta$.
Both bounds are at most $2d$.
\end{proof}

\subsection{One missing edge and two local pairs}\label{sec:local}

Suppose $xy$ is the only missing edge of $\pi$ and both $(u,x)$
and $(v,y)$ are local. Then $\Dloc(u,x)=a$ and $\Dloc(v,y)=c$, so
the term for $x,y$ in $(\Dloc\star W\star\Dloc^\T)(u,v)$ attains $d$.
Scanning a row of $W$ for each finite entry of $\Dloc$ would cost
$O(n^2q)$ time. Instead, we group entries by rounded values and
apply \cref{lem:mixed}. The classes containing the three entries of
$\pi$ give a mark for $(u,v)$. Its witness may use a different middle
edge and replace either the prefix or the suffix by three local steps
(\cref{fig:walks}).

\paragraph{Which side takes the detour?}
By \cref{lem:light} we may assume $a+c\le2w$. Orient $\pi$ so that
$a\ge c$. Then $w\ge c$ and $3c\le d$. Before rounding, a detour
on the right costs at most $d+2c\le5d/3$. On the left, $d+2a$ can
exceed $2d$. We therefore also consider detours via $p(x)$ and $p(v)$
(\cref{sec:block}). The best of the three bounds is
$d+2\min\{a,R_x,R_v\}\le 2d$ since $a+R_x\le a+w\le d$.
Equality is possible, so rounding requires more care on the left.

\paragraph{Why shift the three lengths?}
Consider the tight case $a=w=R_x=R_v=t$ and $c=0$, so $y=v$.
Here $R_u>t$ makes $(u,x)$ local.
All three bounds equal $2d=4t$. Rounding the lengths directly gives
$4g(t)$ for a left detour, which exceeds $4t$ whenever $g(t)>t$.

We would like each term to vanish before rounding in this case.
Subtract the column radius $R_j$ from each prefix length $\Dloc(i,j)$.
On a walk $u,z,u',x',y',v$ as in \cref{fig:walks}, this subtracts
$2R_z+R_{x'}$ in total. Ordering the columns by $(R_j,j)$ ensures
$R_z\le R_{x'}$, so adding $3R_{x'}$ to $W(x',y')$ compensates
for all three subtractions. On $\pi$ in the tight case, $w+3R_x=4R_y$.
We subtract $4R_y$ from this sum, add $4R_y-4R_v$ to the suffix
length and restore $4R_v$ at the output. All three shifted values
are now zero in the tight case.

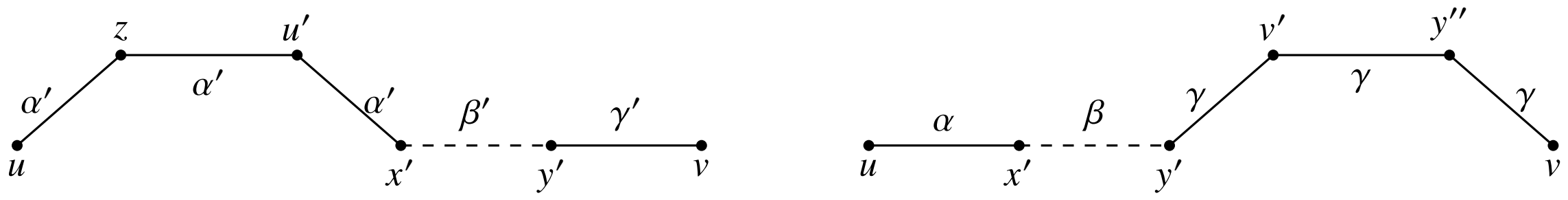
\begin{figure}[!ht]
\centering
\begin{minipage}[t]{.505\linewidth}
\centering
\begin{tikzpicture}[x=1cm,y=.87cm,font=\small,semithick]
  \draw (0,0)--node[left]{$\alpha'$}(1,1)
              --node[below]{$\alpha'$}(2.7,1)
              --node[right]{$\alpha'$}(3.7,0);
  \draw[dashed] (3.7,0)--node[above]{$\beta'$}(5.15,0);
  \draw (5.15,0)--node[above]{$\gamma'$}(6.6,0);
  \foreach \i/\name in {0/u,3.7/{x'},5.15/{y'},6.6/v}
    \fill (\i,0) circle (1.5pt) node[below] {$\name$};
  \foreach \i/\name in {1/z,2.7/{u'}}
    \fill (\i,1) circle (1.5pt) node[above] {$\name$};
\end{tikzpicture}
\begin{equation}\label{eq:leftprice}
   \Dleft(u,v)=\min_{M_L(u,v)=1}
      \{3\alpha'+\beta'+\gamma'+4R_v\}.
\end{equation}
\end{minipage}\hfill
\begin{minipage}[t]{.475\linewidth}
\centering
\begin{tikzpicture}[x=1cm,y=.87cm,font=\small,semithick]
  \draw (0,0)--node[above]{$\alpha$}(1.45,0);
  \draw[dashed] (1.45,0)--node[above]{$\beta$}(2.9,0);
  \draw (2.9,0)--node[left]{$\gamma$}(3.9,1)
               --node[below]{$\gamma$}(5.6,1)
               --node[right]{$\gamma$}(6.6,0);
  \foreach \i/\name in {0/u,1.45/{x'},2.9/{y'},6.6/v}
    \fill (\i,0) circle (1.5pt) node[below] {$\name$};
  \foreach \i/\name in {3.9/{v'},5.6/{y''}}
    \fill (\i,1) circle (1.5pt) node[above] {$\name$};
\end{tikzpicture}
\begin{equation}\label{eq:rightprice}
   \Dright(u,v)=\min_{M_R(u,v)=1}
      \{\alpha+\beta+3\gamma\}.
\end{equation}
\end{minipage}
\caption{The three prefix steps on the left share the shifted value
$\alpha'$. The three suffix steps on the right share the unshifted
value $\gamma$. The dashed step comes from $W$.}
\label{fig:localdetours}
\end{figure}

\paragraph{Grouping entries by rounded values.}
Since either side may be marked, we group the finite entries of each
factor by two rounded values, the first for a right detour and the
second for a left detour.
\begin{equation}\label{eq:keys}
\begin{array}{ccl}
 \text{factor}&\text{entry}&\text{rounded values}\\[2pt]
 A & \Dloc(i,j) & \bigl(g(\Dloc(i,j)),\, g(\Dloc(i,j)-R_j)\bigr)\\
 B & W(i,j) & \bigl(g(W(i,j)),\, g(W(i,j)+3R_i-4R_j)\bigr)\\
 C & \Dloc(i,j) & \bigl(g(\Dloc(i,j)),\, g(\Dloc(i,j)+4R_j-4R_i)\bigr).
\end{array}
\end{equation}
For each triple of classes $(\alpha,\alpha'),(\beta,\beta'),(\gamma,\gamma')$,
apply \cref{lem:mixed} to their $V\times V$ indicator matrices $A,B,C$,
ordering the columns of $A$ by $(R_j,j)$. For each side we minimize
over the triples marking $(u,v)$ on that side (\cref{fig:localdetours}).
Only the marks are needed. There are $O(\log^6 n)$ triples by
\cref{lem:grid}, and each $C$ has $O(nq)$ nonzero entries.

\begin{lemma}\label[lemma]{lem:prices}
For every pair $u,v$, both $\Dleft(u,v)$ and $\Dright(u,v)$ are at
least $d(u,v)$, even if the minimizing triple has $(ABC^\T)_{uv}=0$.
\end{lemma}
\begin{proof}
Fix a triple. By \eqref{eq:allowed}, each marked entry has a walk
of the corresponding form in \cref{fig:walks}. Its middle step
may use any finite entry of $W$, including a diagonal zero.
For $M_R(u,v)=1$, the unshifted values bound the first two steps
by $\alpha,\beta$ and each of the last three by $\gamma$.

For $M_L(u,v)=1$, write the walk as $u,z,u',x',y',v$. Its vertices
$x',y'$ need not be the endpoints of the missing edge on $\pi$.
Since $R_z\le R_{x'}$, the shifted values give
\begin{align*}
 \Dloc(u,z)+\Dloc(u',z)+\Dloc(u',x')&\le 2R_z+R_{x'}+3\alpha'
                              \le 3R_{x'}+3\alpha',\\
 W(x',y')&\le \beta'-3R_{x'}+4R_{y'},\\
 \Dloc(v,y')&\le \gamma'-4R_{y'}+4R_v .
\end{align*}
Adding the inequalities cancels the terms involving $R_{x'}$ and
$R_{y'}$. Each finite entry represents a walk in the undirected graph,
so in both cases the estimate is at least $d(u,v)$.
\end{proof}

\subsection{Estimates via pivots for one missing edge}\label{sec:block}

\begin{figure}[ht]
\centering
\begin{tikzpicture}[x=1cm,y=1cm,font=\small,semithick]
  \foreach \shift in {0,7.5}{
    \begin{scope}[xshift=\shift cm]
      \foreach \x in {0,...,5} \fill (1.15*\x,0) circle (1.5pt);
    \end{scope}
  }
  \foreach \x/\name in {0/u,1/x,2/y,3/v,4/{p(v)},5/v}
    \node[below] at (1.15*\x,0) {$\name$};
  \draw (0,0)--node[above]{$a$}(1.15,0);
  \draw[dashed] (1.15,0)--node[above]{$w$}(2.3,0);
  \draw (2.3,0)--node[above]{$c$}(3.45,0)--node[above]{$R_v$}(4.6,0)
    --node[above]{$R_v$}(5.75,0);
  \draw[thin] (0,-.55) |- (2.3,-.66) -| (4.6,-.55);
  \node[below] at (2.3,-.66) {$P_1(p(v),u)$};
  \begin{scope}[xshift=7.5cm]
    \foreach \x/\name in {0/u,1/x,2/{p(x)},3/x,4/y,5/v}
      \node[below] at (1.15*\x,0) {$\name$};
    \draw (0,0)--node[above]{$a$}(1.15,0)--node[above]{$R_x$}(2.3,0)
      --node[above]{$R_x$}(3.45,0);
    \draw[dashed] (3.45,0)--node[above]{$w$}(4.6,0);
    \draw (4.6,0)--node[above]{$c$}(5.75,0);
    \draw[thin] (0,-.55) |- (1.15,-.66) -| (2.25,-.55);
    \draw[thin] (2.35,-.55) |- (4,-.66) -| (5.75,-.55);
    \node[below] at (1.15,-.66) {$L(u,p(x))$};
    \node[below] at (4,-.66) {$\Pdir(p(x),v)$};
  \end{scope}
\end{tikzpicture}
\caption{Detours through $p(v)$ and $p(x)$ when $xy$ is the only
missing edge (dashed). The brackets indicate which parts of the
walks contribute to each matrix. On the left, $P_1$ traverses the
bracketed part from right to left.}
\label{fig:onepivot}
\end{figure}
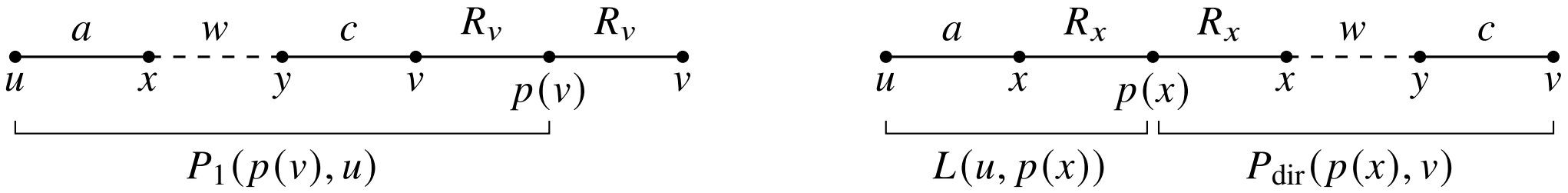

Before rounding, the left detour and a detour through $p(x)$ already
give $d+2\min\{a,R_x\}\le2d$. To see why we also use $p(v)$, keep
$a=w=R_x=t$ and $y=v$ in the example of \cref{sec:local}, but let
$R_v<t$. Both bounds still equal $2d$, yet the shifted edge weight
$4(t-R_v)$ may now round up. For example, if $t=1025$ and $R_v=2$,
then $g(4092)=4096$. A detour through $p(v)$ leaves $2(t-R_v)$ for
rounding. \Cref{fig:onepivot} shows how we obtain the two estimates.

\paragraph{The pivot of the target vertex.}
For each pair we can look up $p(v)$ directly. We take the shortcut
from $v$ to $p(v)$ and use $P_1$ for the rest of the walk, giving
$R_v+P_1(p(v),u)$. From $p(v)$ we can return to $v$, follow the
suffix to $y$, cross $yx$ and follow the prefix to $u$. Since
$P_0(p(v),y)\le R_v+c$, the arguments of $g$ in $\crossop_1(P_0)$
for this crossing are bounded above by
\begin{equation}\label{eq:vroute}
                     R_v+c-R_y,\qquad w+R_y-2R_x .
\end{equation}

\paragraph{The pivot of an endpoint of the missing edge.}
The pivot $p(x)$ depends on the unknown endpoint $x$. We group
the local prefixes from $u$ by $p(x)$ and keep the shortest walk
to each $p\in S$ that ends with the shortcut from $x$ to $p$.
\begin{equation}\label{eq:localpivot}
 L(u,p)=\min_{x:\,p(x)=p}\{\Dloc(u,x)+R_x\}.
\end{equation}
Each local pair contributes to one entry, so $L$ has $O(nq)$ finite
entries. Sorting the pairs by $(u,p(x))$ gives $L$ in $\Ot(nq)$ time.

For $p=p(x)$, the prefix and shortcut give $L(u,p)\le a+R_x$.
Returning to $x$ and following $\pi$ gives $\Pdir(p,v)\le R_x+w+c$.
Both bounds equal $2R_v$ in the tight case of \cref{sec:local}.
We would therefore like to compute
\[
  4R_v+\min_{p\in S}
    \{g(L(u,p)-2R_v)+g(\Pdir(p,v)-2R_v)\}.
\]
The left factor depends on the output column $v$, so a single
min-plus product does not suffice. In order of increasing $R_v$,
each finite entry $g(L(u,p)-2R_v)$ changes only $O(\log n)$ times.
Within a block of targets, we use one product for all entries that
stay constant and scan the other entries directly. In these scans
we can omit rounding, which can only improve the estimate.

\begin{lemma}[Grouping targets by radius]\label[lemma]{lem:blocks}
For any fixed $0<s<1$, we can compute a matrix $\Dblock$ with
$\Dblock(u,v)\ge d(u,v)$ for all $u,v$ such that, for every local pair
$(u,x)$ and every $v$,
\begin{equation}\label{eq:blockgoal}
   \Dblock(u,v)\le 4R_v+g(\Dloc(u,x)+R_x-2R_v)+g(\Pdir(p(x),v)-2R_v).
\end{equation}
The running time is $\Ot(n^{s+\omega(1,1-b,1-s)+o(1)}+n^{2+b-s})$.
\end{lemma}
\begin{proof}
Sort the targets by nondecreasing radius and divide them into
consecutive blocks of size $\lceil n^{1-s}\rceil$, except possibly
for a smaller last block. Fix a block $I$ with minimum and maximum
radii $R_-,R_+$. For each finite $L(u,p)$, test whether
\begin{equation}\label{eq:constant}
             g(L(u,p)-2R_-)=g(L(u,p)-2R_+).
\end{equation}
By monotonicity, equality holds exactly when the rounded value is
constant throughout $I$ (\cref{fig:blocks}).

\begin{figure}[ht]
\centering
\begin{tikzpicture}[x=1.22cm,y=.64cm,font=\small]
  \draw[thin,black!55] (-.6,0)--(8.6,0);
  \foreach \x in {0,...,8}{
    \pgfmathtruncatemacro{\rval}{10+\x}
    \node[below=1pt] at (\x,0) {$\rval$};
  }
  \node[anchor=east] at (-.7,-.33) {$R_v$};
  \foreach \x in {2.5,5.5} \draw[dashed,thin] (\x,-.73)--(\x,2.5);
  \draw[semithick] (0,2)--(3.5,2)--(3.5,.65)--(8,.65);
  \foreach \x in {0,1,2,3} \fill (\x,2) circle (1.6pt);
  \foreach \x in {4,...,8} \fill (\x,.65) circle (1.6pt);
  \node[anchor=east] at (-.7,2) {$2096$};
  \node[anchor=east] at (-.7,.65) {$2080$};
  \foreach \x/\lab in {1/product,4/direct scan,7/product}
     \node at (\x,-1.22) {\lab};
\end{tikzpicture}
\caption{The rounded value $g(L(u,p)-2R_v)$ for $L(u,p)=2107$ and
$h=7$. Only the middle block contains a change, so for this $(u,p)$
we scan just the targets with radii $13,14,15$.}
\label{fig:blocks}
\end{figure}
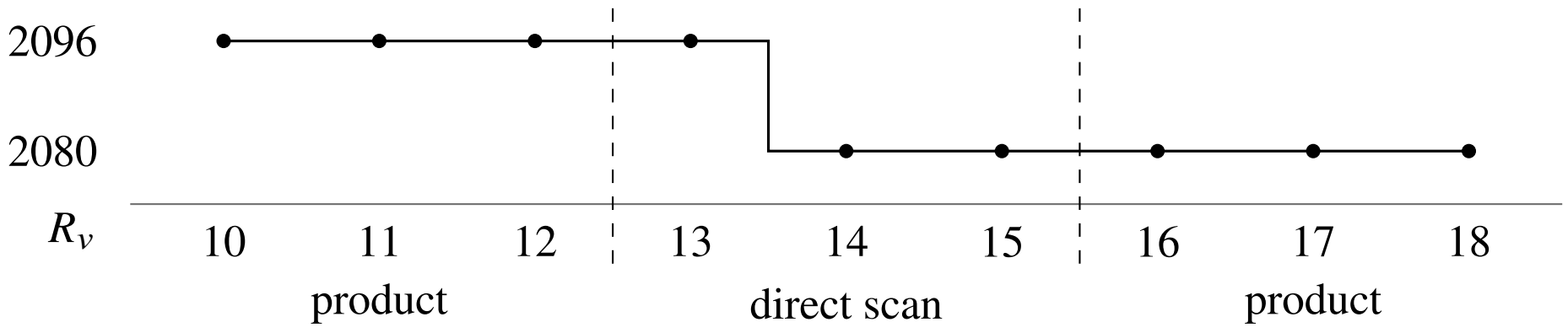

In the $V\times S$ matrix $X_I$, store this common value for each
finite $L(u,p)$ satisfying \eqref{eq:constant} and $+\infty$ elsewhere.
For $p\in S$ and $v\in I$, set
$Y_I(p,v)=g(\Pdir(p,v)-2R_v)$ and initialize
\[
          \Dblock(u,v)=4R_v+(X_I\star Y_I)(u,v).
\]
For each finite $L(u,p)$ that fails \eqref{eq:constant}, keep
$u,p$ fixed and scan only the targets $v\in I$. For each such $v$,
use the unrounded sum to update
\[
   \Dblock(u,v)\gets\min\{\Dblock(u,v),L(u,p)+\Pdir(p,v)\}.
\]

The vertices attaining $L(u,p)$ and $\Pdir(p,v)$ may differ, but
the two walks meet at $p$. Thus their sum is at least $d(u,v)$.
Rounding the shifted terms up and restoring the offsets preserves
this bound. Conversely, fix any local pair $(u,x)$ and take $p=p(x)$.
The product uses the rounded sum for this pivot or the scan uses
the unrounded sum, which is no larger. Since
$L(u,p)\le\Dloc(u,x)+R_x$, monotonicity gives \eqref{eq:blockgoal}.

For fixed $u,p$, the rounded values form a nonincreasing sequence
with $O(\log n)$ distinct values by \cref{lem:grid}. A direct scan
is needed only if a change occurs \emph{within} the block.
Each of the $O(nq)$ finite entries of $L$ therefore requires scans
in only $O(\log n)$ blocks. The total time for these scans is
\[
   O(nq\log n\cdot\lceil n^{1-s}\rceil)=\Ot(n^{2+b-s}).
\]

Both factors already contain rounded values. As in \cref{cor:rounded},
each block requires $O(\log^2 n)$ Boolean products of dimensions
$(n,\Ot(n^{1-b}),O(n^{1-s}))$. Testing \eqref{eq:constant} takes
$O(nq)=O(n^{2-b})$ time per block since $b<1/2$.
Over $O(n^s)$ blocks, the products and all input and output scans
take $\Ot(n^{s+\omega(1,1-b,1-s)+o(1)})$ time.
\end{proof}

\newpage
\subsection{Stretch analysis for two local pairs}\label{sec:margin}

\Cref{lem:prices} rules out underestimates for every triple.
For the upper bound we need only the triple determined by $\pi$.
Its rounded values bound the estimate even if a different walk
certifies the mark.

\begin{lemma}\label[lemma]{lem:local}
Suppose a shortest $u$--$v$ path has a unique missing edge $xy$,
both $(u,x)$ and $(v,y)$ are local, $a\ge c$ and $a+c\le2w$.
Then at least one of $\Dleft(u,v)$, $\Dright(u,v)$,
$\Dblock(u,v)$ and $R_v+P_1(p(v),u)$ is at most $2d$.
\end{lemma}
\begin{proof}
Take the classes containing $\Dloc(u,x)=a$, $W(x,y)=w$ and
$\Dloc(v,y)=c$. Since $A_{ux}B_{xy}C_{vy}=1$, \eqref{eq:cover}
gives $M_L(u,v)=1$ or $M_R(u,v)=1$ for this triple.

\emph{A detour on the right.}
If $M_R(u,v)=1$, we have
\[
  \Dright(u,v)\le g(a)+g(w)+3g(c)\le (1+\eta)(a+w+3c)\le2d .
\]
Indeed, $a,w\ge c$ implies $3c\le d$. Thus the unrounded bound
$d+2c$ is at most $5d/3$, and $(1+\eta)5/3\le2$.

\emph{A detour on the left.}
Otherwise $M_L(u,v)=1$, so \eqref{eq:keys} and \eqref{eq:leftprice} give
\[
  \Dleft(u,v)\le 3g(a-R_x)+g(w+3R_x-4R_y)+g(c+4R_y-4R_v)+4R_v .
\]
Before rounding, the right-hand side is $d+2a$. The two pivot
estimates have unrounded bounds $d+2R_x$ and $d+2R_v$. We will
bound all three rounding errors in terms of the slack $\Delta$
of the best of these bounds. Set
\begin{equation}\label{eq:budget}
       t=\min(a,R_x,R_v),\qquad
       \Delta=d-2t=(a-t)+(w-t)+c .
\end{equation}
All three summands are nonnegative since $t\le R_x\le w$ and $t\le a$.
Thus $a,w,R_x,R_v$ lie in $[t,t+\Delta]$, using
$R_v\le R_y+c\le w+c$. This is where the estimate via $p(v)$ helps.
Since $t\le R_v$, we also have
\[
       0\le w-R_y\le w+c-R_v\le (w-t)+c\le\Delta .
\]
In particular, $R_x,R_y\in[w-\Delta,w]$.

For the left detour, the three arguments of $g$ satisfy
\begin{align*}
        |a-R_x|&\le\Delta,\\
        |w+3R_x-4R_y|&\le (w-R_y)+3|R_x-R_y|\le4\Delta,\\
        |c+4R_y-4R_v|&\le c+4|R_y-R_v|\le5\Delta .
\end{align*}
Since the first term occurs three times, the sum of these bounds with
multiplicities is $(3+4+5)\Delta=12\Delta$. By \eqref{eq:offsets},
$\Dleft(u,v)\le d+2a+12\eta\Delta$.

For the estimate via $p(x)$, substitute $\Pdir(p(x),v)\le R_x+w+c$
in \eqref{eq:blockgoal}. The resulting upper bounds on the two
arguments of $g$ are
\[
 (a-R_v)+(R_x-R_v),\qquad (R_x-R_v)+(w+c-R_v).
\]
Each difference has magnitude at most $\Delta$. By \cref{obs:offsets},
$\Dblock(u,v)\le d+2R_x+4\eta\Delta$.

For the estimate via $p(v)$, the first bound in \eqref{eq:vroute}
lies in $[0,2c]$ since $|R_v-R_y|\le c$. The second equals
$2(w-R_x)-(w-R_y)$ and lies in $[-\Delta,2\Delta]$. Appending the
prefix of length $a$ gives $R_v+P_1(p(v),u)\le d+2R_v+4\eta\Delta$.

Taking the minimum and using \eqref{eq:budget} gives
\[
           \min\{\Dleft(u,v),\Dblock(u,v),R_v+P_1(p(v),u)\}
           \le d+2t+12\eta\Delta
                    =2d-(1-12\eta)\Delta\le 2d .\qedhere
\]
\end{proof}

\newpage
\subsection{The complete algorithm and its running time}\label{sec:time}

For a candidate matrix $U$, $\operatorname{relax}(U)$ sets
$\widehat D\gets\min\{\widehat D,U,U^\T\}$ entrywise.

\newcounter{algline}
\begin{center}
\newcommand{\algstep}[1]{\refstepcounter{algline}\label{step:#1}\thealgline}
\begin{minipage}{.97\linewidth}
\small
\hrule\smallskip
\textbf{Randomized 2-APASP} \hfill Input $G$, parameters $b,\lambda,s$
\smallskip\hrule\smallskip
\begin{tabular}{@{}r@{\quad}l@{}}
\algstep{init} & Compute $\Gamma(u,q)$ for all $u$, then $S$, the pivots, the radii, $K$ and $\Dloc$ as in \cref{sec:rows}.\\
\algstep{K} & Initialize $\widehat D$ with the $2$-APASP estimates for $K$ from \cref{sec:multicase}.\\
\algstep{far} & Compute $\Dvia$ from distances estimated in $G$ as in \cref{sec:multicase} and call $\operatorname{relax}(\Dvia)$.\\
\algstep{rows} & Form $P_0,\Pdir$ by \eqref{eq:rows} and $P_1,P'_1,P_2$ by \eqref{eq:xy}.\\
\algstep{joins} & Relax both estimates in \eqref{eq:twojoins} and all three estimates in \cref{tab:missing}.\\
\algstep{block} & Form $L$ by \eqref{eq:localpivot}, compute $\Dblock$ by \cref{lem:blocks} and call $\operatorname{relax}(\Dblock)$.\\
\algstep{target} & Relax the matrix with entries $R_v+P_1(p(v),u)$.\\
\algstep{empty} & Initialize $\Dleft$ and $\Dright$ to $+\infty$.\\
\algstep{loop} & \textbf{for each} triple of classes from \eqref{eq:keys} with indicator matrices $A,B,C$ \textbf{do}\\
\algstep{bool} & \quad Compute $M_L,M_R$ by \cref{lem:mixed}, ordering the columns of $A$ by $(R_j,j)$.\\
\algstep{update} & \quad Update $\Dleft$ on the marks in $M_L$ by \eqref{eq:leftprice} and $\Dright$ on the marks in $M_R$ by \eqref{eq:rightprice}.\\
\algstep{both} & Call $\operatorname{relax}(\Dleft)$ and $\operatorname{relax}(\Dright)$.\\
\algstep{return} & \textbf{return} $\widehat D$.
\end{tabular}
\smallskip\hrule
\end{minipage}
\end{center}

\begin{proof}[Proof of \cref{thm:rand}]
\emph{Correctness.}
All candidates are upper bounds on distances. Indeed,
$\DK(u,v)\ge d(u,v)$, and \cref{lem:light} gives the same guarantee
for $\Dvia$. The pivot products preserve upper bounds since the
offsets cancel and $g$ rounds up. \Cref{lem:prices,lem:blocks}
handle the remaining candidates.

Fix a shortest $u$--$v$ path $\pi$. If it has no missing edge,
line~\ref{step:K} suffices since $\DK(u,v)=d$. If any missing edge
has weight at most $d/3$, line~\ref{step:far} suffices by
\cref{lem:light}. This includes every path with at least three
missing edges. For two missing edges, line~\ref{step:joins}
applies \cref{lem:twoRand}.

It remains to consider one missing edge $xy$ of weight $w>d/3$.
Then $a+c=d-w<2w$. If $(u,x)$ or $(v,y)$ is nonlocal, \cref{lem:nonlocal}
applies to line~\ref{step:joins}.
Otherwise orient $\pi$ so that $a\ge c$. Lines~\ref{step:block}--\ref{step:both}
include all four estimates of \cref{lem:local}. Since each relaxation
includes both orientations, \eqref{eq:goal} holds on every terminating execution.

\begin{table}[ht]
\centering\small
\caption{Running time exponents for the randomized algorithm, up to
$o(1)$, both in expectation and with high probability.}
\label{tab:resources}
\begin{tabular*}{\linewidth}{@{\extracolsep{\fill}}ll@{}}
\toprule
Operation & Exponent bound\\
\midrule
Nearest vertices, pivots and searches in $K$, including $2$-APASP & $2$\\
Estimates from $S$ in $G$ and rounded pivot products & $\max\{2.1,\omega(1,1-b,1)\}$\\
Boolean products with detour witnesses & $\max\{2+\lambda,1+4\lambda,\omega(1,1-2\lambda,1)\}$\\
Extending rectangles using $C^\T$ & $2+b-\lambda$\\
Matrix multiplication over all target blocks & $s+\omega(1,1-b,1-s)$\\
Scanning blocks where \eqref{eq:constant} fails & $2+b-s$\\
\bottomrule
\end{tabular*}
\end{table}

\emph{Running time.}
\Cref{tab:resources} summarizes the costs. Since $b<1/2$, the nearest
vertices and the estimates in $K$ take
$\Ot(n^2+nq^2+nq\sqrt n)=\Ot(n^2)$ time. Each application of $\Phi_K$
costs $\Ot(|S|(n+|E(K)|))=\Ot(n^2)$. For the estimates from $S$ in $G$,
take $\kappa=10$ and $r=1-b$ in \eqref{eq:mssp}. The products for
$\Dvia$, $\crossop_j$ and $\joinop_{i,j}$ each require $O(\log^2 n)$
Boolean products with dimensions $(n,n,|S|)$ up to permutation
(\cref{cor:rounded}).

On line~\ref{step:bool}, substituting $k=\lceil n^\lambda\rceil$
and $T=k^2$ in \eqref{eq:booltime} gives the third row of the table.
Extending the rectangles costs $\Ot((n/k)(m_C+n))=\Ot(n^{2+b-\lambda})$
since $m_C=O(nq)$. There are only $O(\log^6 n)$ triples, and updating
the estimates for a triple takes $O(n^2)$ time. The last two rows
follow from \cref{lem:blocks}. Forming $L$ costs $\Ot(nq)$ time.

\pagebreak[3]
\emph{Choosing the parameters.}
For fixed $b$, the costs of enumerating witnesses and extending
rectangles have exponents $2+\lambda$ and $2+b-\lambda$.
Balancing them gives $\lambda=b/2$. We take $s=b/2$ as well,
the smallest value for which the direct scans in \cref{lem:blocks}
do not exceed this bound.

Write $\delta=\lambda=s=b/2$, $r=1-2\delta$ and $z=1-\delta$.
It remains to balance $2+\delta$ against the cost of the block
products. Since $1\ge z\ge r>1/2$, we have $r(1+z)>z$.
The second case of \eqref{eq:mm} therefore gives
\begin{equation}\label{eq:balance}
 \delta+\omega(1,r,z)
 \le \delta+\frac{(r+z+rz)^2}{4rz}
 =2+\frac{(rz-\delta)^2}{4rz}.
\end{equation}
Equating this bound to $2+\delta$ gives $(rz-\delta)^2=4\delta rz$.
Since $rz>\delta$ for $0<\delta<1/4$, we obtain
\[
 (1-2\delta)(1-\delta)=(3+2\sqrt2)\delta,\qquad
 \delta_*=\frac{3+\sqrt2-\sqrt3-\sqrt6}{2}=0.1163365060\ldots .
\]
The remaining exponents are bounded by $2.1$, $1+4\delta$ and
$\omega(1,r,1)\le 1+r+1/(4r)$. All are strictly below $2+\delta_*$
at $\delta=\delta_*$. Thus the running time is $n^{\gamma_*+o(1)}$,
where $\gamma_*=2+\delta_*$.

For the numerical bound in the abstract, take $\lambda=s=0.11633651$
and $b=0.23267302$. Then $1+r+1/(4r)<2.093133327$ and the right-hand
side of \eqref{eq:balance} is below $2.116336502$. Every exponent in
\cref{tab:resources} is thus at most $2.11633651<\Srand$.

\emph{Randomness.}
Only line~\ref{step:bool} uses randomness. In each degree interval
of \cref{lem:ordered}, a trial is accepted with conditional probability
at least $1/2$. Hence the algorithm terminates almost surely, with at
most two trials in expectation per interval. Each of $O(\log^6 n)$
triples requires two calls to \cref{lem:ordered}, each with $O(\log n)$
intervals. The probability of more than $j$ trials in a fixed interval
is at most $2^{-j}$. A union bound over all intervals in all components
gives $O(\log n)$ trials per interval with high probability. Thus
the same exponent holds in expectation and with high probability.
\end{proof}

\section{Conclusion}\label{sec:conclusion}

For undirected graphs with polynomially bounded nonnegative integer
edge weights, we obtain a deterministic $2$-APASP algorithm running
in $n^{2.146447+o(1)}$ worst-case time. It matches the dependence on
$n$ of the $(2+\varepsilon)$-approximation of \papercite{Dory}{Dory et al.}
for every value of the trade-off parameter. For two missing edges,
our offsets ensure that rounding increases the upper bound on the
walk length by at most a constant fraction of the remaining slack.

The randomized algorithm avoids computing $\Done$ for all pairs.
For a single missing edge with a local prefix and suffix, it combines
Boolean products with detour witnesses and distance estimates via
pivots. This gives a running time of $n^{\Srand+o(1)}$ in expectation
and with high probability. Every returned estimate has stretch at most two.

\section{Use of AI}\label{sec:ai}

Discussions with GPT~6.2~Astra, GPT~6.2~Sol, and GPT~6.3~Astra helped me
develop some of the ideas in this paper and work out parts of the proofs.
I also used these models to help draft the paper and directed them to
revise and polish the manuscript based on my sentence-by-sentence feedback.

\end{document}